\documentclass[draft]{agujournal2019}
\usepackage{array}
\usepackage{url}
\usepackage{lineno}
\usepackage{soul}
\usepackage{amsmath,amssymb}
\usepackage{xcolor}
\usepackage{graphicx}
\usepackage[final]{pdfpages}

\let\linenumbers\relax
\draftfalse
\journalname{JGR: Solid Earth}

\begin{document}

\title{Isolating Predictable Subduction Dynamics from Noise using Physics-Based Filtering}

\authors{Victoria Keane\affil{1}, Thomas Poulet\affil{2}, Manolis Veveakis\affil{1}}
\affiliation{1}{Department of Civil and Environmental Engineering, Duke University, Durham, NC 27708, USA}
\affiliation{2}{Earth Process Models, CSIRO, Kensington, WA 6151, Australia}
\correspondingauthor{Victoria Keane}{victoria.keane@duke.edu}

\begin{keypoints}
\item One multi-physical model filters GNSS slow slip records in eleven subduction margins and recovers published recurrence times from data alone
\item Brittle earthquakes increase during shallow slow slip but not in deeper regions, where slow slip is accompanied by tremor
\item Forecasts from the physics filter reproduce the amplitude and recurrence of the slow slip cycle better than a smoothing filter
\end{keypoints}

\begin{abstract}
Slow slip events within subduction zones offer a unique window into the physics underlying plate dynamics. The subducting plate drives dehydration reactions in the fault, causing cyclical slip and observable surface displacements. We extend a thermo-poro-mechanical model of this process as a physics-based filter and apply it, with the same two physical modes, to eleven subduction margins: Hikurangi and Kapiti/Manawatu (New Zealand); Cascadia (USA/Canada); Cook Inlet (USA); Boso, the Bungo Channel, and Yaeyama (Japan); Guerrero and Oaxaca (Mexico); Nicoya (Costa Rica); and Manta (Ecuador). We calibrate the filter in Cascadia, where slow slip follows a single regular mode, and in Hikurangi, where it alternates between two and the transitions align with nearby M5+ earthquakes. The transitions are picked from GNSS displacement alone, and where the threshold is stable their spacing matches published slow slip recurrence, from half a year in Yaeyama to more than six years in the Bungo Channel (correlation 0.99 across seven margins). Where slow slip is shallow, brittle earthquakes near the slow slip patch are 1.2--1.3 times more frequent during releases, and, where it is deep, we see no brittle response, except a weak one in the Bungo Channel. In Hikurangi, forecasts from the filtered phase space anticipate the release and reloading of the following year, and across margins they reproduce the amplitude and recurrence of the slow slip cycle better than a conventional smoothing filter. A single physical model thus describes slow slip worldwide, anticipates its cycles, and shows how depth controls its coupling to seismicity.
\end{abstract}

\section*{Plain Language Summary}
Slow slip events, where one tectonic plate slides beneath another over weeks to months rather than seconds, repeat on an internal physical clock and can be measured by GPS stations at the surface.  GPS records are noisy, however, and much of the signal is hidden.  We filter these records with a physical model of how heat and fluids released from rocks on the plate boundary drive each slow slip cycle.  Applied to eleven subduction zones around the Pacific, the model finds from the GPS data alone how often slow slip repeats in each region, from twice a year to every six to seven years. In regions where slow slip occurs at shallow depth, small earthquakes become more frequent during each slow slip event, and in deeper regions they do not.  Forecasts made from the filtered records keep the size and rhythm of the slow slip cycle better than forecasts from standard smoothing methods.  Together, these results show how one physical model can read the clock of slow slip worldwide and identify where it is linked to earthquakes.

\section{Introduction}

Slow Slip Events (SSEs) are episodic releases of tectonic energy that occur over days to weeks, in contrast to their quick-slip counterparts that rupture in seconds. These events are widely observed in subduction zones and often exhibit periodic or quasi-periodic recurrence, making them a useful system for investigating fault dynamics \cite{dragert, wallace2010, voss, kodaira, hirose1999, obara2002, gualandi2025}.

Historically, seismic forecasting from physical laws has remained out of reach. The unpredictable cascade of fast-slip earthquakes depends on initial stress and frictional conditions that cannot be resolved at depth, forcing the field to rely heavily on probabilistic models \cite{geller1997, jordan2006, bayona2026}. However, the prolonged nature of SSE fault movements provides a new window into these hidden mechanics, offering continuous, observable surface displacements that constrain the driving physical processes.

In recent decades, SSEs have been extensively studied thanks to the widespread deployment of Global Navigation Satellite System (GNSS) stations \cite{part3, wallace2010, kodaira, Hulbertetal2020, dragert, hirose1999, gualandi2025}. Data-driven methods use machine learning to recover the timing of laboratory earthquakes from the acoustic signal alone \cite{rouetleduc2017} and to track the build-up of seismic energy before Cascadia SSEs \cite{Hulbertetal2020}. Dynamical approaches analyze the GNSS records directly and show that slow slip carries low-dimensional, deterministic structure that can be followed in near real time \cite{Gualandietal2020, gualandi2025}. These approaches extract structure from the data without assuming a particular physical mechanism. Physics-based models, in contrast, start from the mechanics of the interface and reproduce the cycles of slow slip at a given margin \cite{part1, part2, part3, slowslip, poulet2026}, but they have so far been calibrated one location at a time.

\subsection{Slow Slip and Subduction Dynamics}
\label{sec:physics}

\begin{figure}[tbhp]\centering
\includegraphics[width=\textwidth]{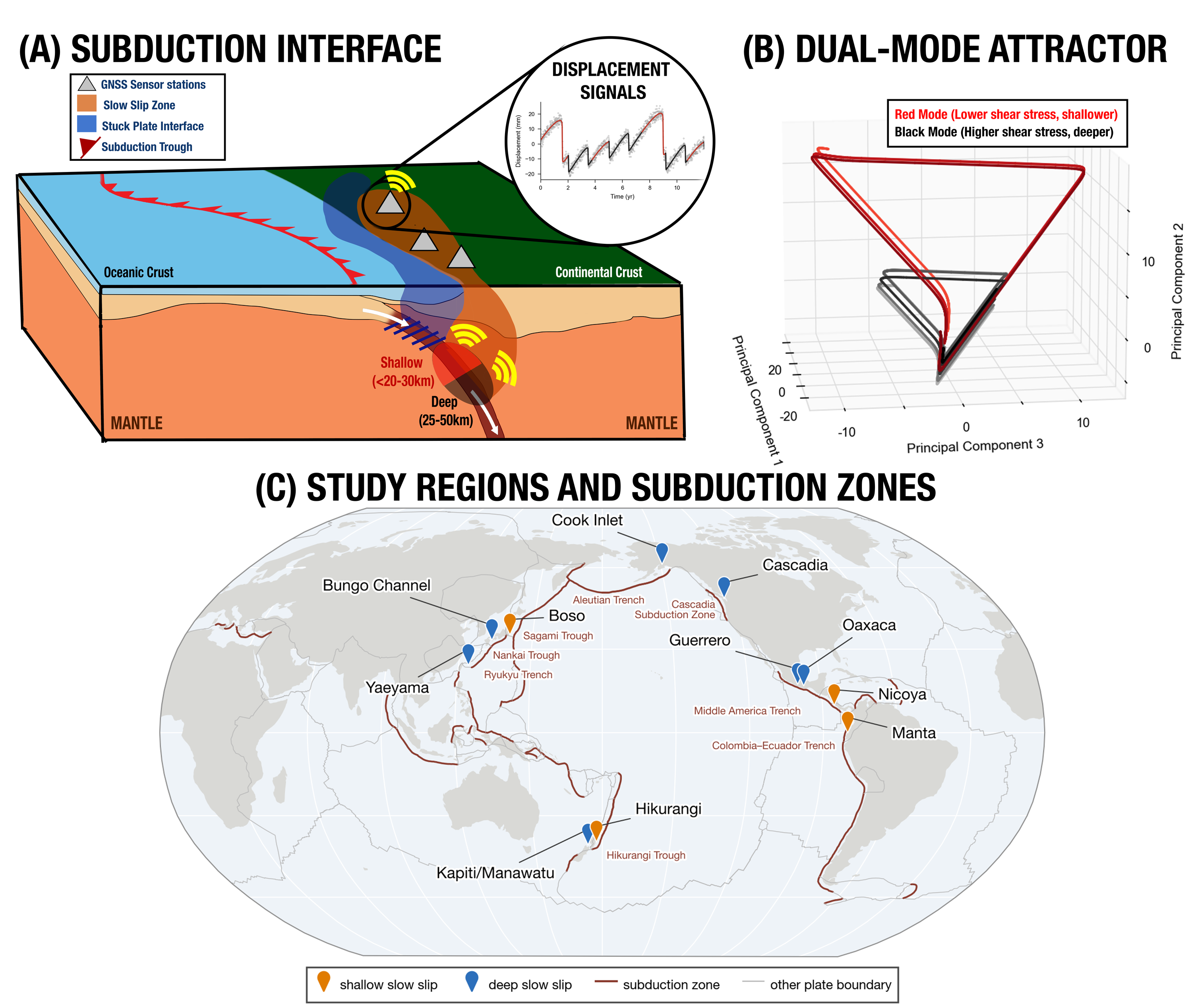}
\caption{\textbf{Physics of the subduction interface.}
Slow slip is modeled as a thermo-poro-mechanical instability of the plate interface. Frictional heating triggers an endothermic dehydration reaction where the released fluid raises the pore pressure and lowers the effective stress, so the interface slips slowly rather than seismically. The cycle then repeats as the fluid diffuses. The Gruntfest number, $Gr$, which reflects the shear stress on the interface, sets the period and size of each cycle. Two values of $Gr$ give the red mode (lower $Gr$, larger and longer cycles, shallower) and the black mode (higher $Gr$, smaller and more frequent cycles, deeper), and the interface relaxes from the red toward the black mode until a transition resets it. \textbf{(A)} Schematic of a subduction zone with the locked plate interface, the slow slip zone, and the GNSS stations above it, with the red mode on the shallower part of the slow slip zone and the black mode on the deeper part; depths are the typical ranges of shallow and deep slow slip in the margins studied. The inset shows synthetic displacement from the two-mode model with 2~mm of noise added to mimic GNSS positions. \textbf{(B)} Phase space of the same series, in which the red mode traces the larger limit cycle and the black mode the smaller one inside it. \textbf{(C)} The 11 margins studied, with pins at the mean position of the GNSS stations in each, colored by the depth of slow slip (orange shallow, blue deep). Subduction zones are shown in red and other plate boundaries in gray \cite{bird2003}. Exact station locations are given at \url{https://vkeane29.github.io/Slow-Slip-Atlas/}.}
\label{fig:concept}
\end{figure}

Slow slip occurs where the subduction interface changes from locked to freely slipping, a transition found at depth in most margins and near the trench in some (Fig.~\ref{fig:concept}). We model this region as a thermo-poro-mechanical 1D shear zone under continuous tectonic loading, described by a nonlinear coupled system of partial differential equations (PDEs) for the normalized (dimensionless) pore pressure ($\Delta p$) and temperature ($T$) \cite{part1, part2, part3}:
\begin{align}
\frac{\partial \Delta p}{\partial t} &= \frac{\partial}{\partial z} \left[ \frac{1}{Le} \frac{\partial \Delta p}{\partial z} \right] + \Lambda \frac{\partial T}{\partial t} + (1 - \phi_p)(1 - s) \mu_r e^{\frac{Ar \delta T}{1 + \delta T}} \label{eq:pressure}\\
\frac{\partial T}{\partial t} &= \frac{\partial^2 T}{\partial z^2} + \left[ Gr (1 - \Delta p)^{-1/N} e^{\frac{\alpha Ar}{1 + \delta T}} - (1 - \phi_p)(1 - s) \right] e^{\frac{Ar \delta T}{1 + \delta T}} \label{eq:temperature}
\end{align}
Physically, these equations describe the thermally activated dehydration of serpentine minerals, which has been identified as a dominant driver of instability within subduction zones \cite{dobson, part3}. The observable displacement $u$ of the surface is then calculated as a function of the unobservable (state) variables $\Delta p$ and $T$, as $u=u_0 (1 - \Delta p)^{-1/N} e^{\frac{\alpha Ar}{1 + \delta T}}$. The model includes dimensionless numbers like the Gruntfest $Gr$ and Lewis $Le$ numbers incorporating the stresses at the subduction interface area, as well as material properties like the activation energy of the dehydration process (Arrhenius number $Ar$), the reaction rate ($\mu_r$), and thermal pressurization $\Lambda$. All mathematical details as well as variable definitions can be found in \citeA{part1,part2,part3}.

The episodic nature of slow slip emerges from the competition between generation and diffusion. As the overriding plate creeps, frictional deformation heats the shear zone until the temperature crosses an Arrhenius activation threshold and triggers an endothermic dehydration reaction. The released fluid raises the pore pressure ($\Delta p$) and lowers the effective stress across the interface, which suppresses further frictional heating and keeps the slip slow rather than seismic. As the fluid diffuses away, pore pressure falls, heating resumes, and the cycle repeats \cite{part1, part2}.

The character of this cycle is set by the Gruntfest number $Gr$, the ratio of heat generation to thermal diffusion, which can be thought of as the regional shear stress that tectonic loading applies to the subduction interface \cite{part1, part2, part3}. Above a critical value of $Gr$, steady creep becomes unstable and the interface settles onto a limit cycle, a closed loop in its state variables that is seen at the surface as recurring slow slip, with a period and amplitude that both decrease as $Gr$ increases \cite{part1, part2} (Supporting Information, Text~S1 and Table~S1). 

Two values of $Gr$ are central to this study, and we refer to them as the red and black modes. They are derived from the same coupled PDE system with the material parameters of \citeA{part3} (Table 3, p. 4618) and differ only in the applied shear and normal stresses. The red mode (lower shear stress, $Gr = 1.1\times10^{-6}$) lies closest to the critical value, where the cycle has its largest amplitude and longest period ($\sim$2~yr, 25~mm). It is the fundamental mode of the oscillator and the shallower of the two. The black mode (higher shear stress, $Gr = 2.5\times10^{-6}$) produces more frequent, smaller events ($\sim$14 months, 10~mm) and lies deeper, since the depth of the instability increases with $Gr$ \cite{part3}. An interface that moves between the two modes traces two nested loops in its phase space, the larger red loop and the smaller black loop inside it (Fig.~\ref{fig:concept}).

\subsection{Slow Slip and Earthquakes}
\label{sec:earthquakes}

Slow slip and ordinary earthquakes are not independent. Swarms of small earthquakes accompany shallow SSEs in Hikurangi \cite{delahaye2009, yarce2019}, the Boso Peninsula \cite{ozawa2007, hirose2012}, and central Ecuador \cite{vallee2013}, while deep SSEs in Cascadia and southwest Japan are accompanied by tremor and low-frequency earthquakes rather than brittle seismicity \cite{rogers2003, obara2002, hirose2005}. Slow slip has also preceded several large earthquakes \cite{obarakato2016, dixon2014}, and a recent global compilation reports earthquake rates up to three times higher near and during SSEs \cite{dascher2024}. The physics above ties each slow slip cycle to the temperature and stress state of the interface, so it should also tell us where this coupling to earthquakes is expected, and where it is not.

Here we use the thermo-poro-mechanical framework as a physics-based filter of GNSS displacement across eleven subduction margins, with the transitions between modes picked from the data alone and the same two physical modes fit everywhere. We calibrate the filter in Cascadia, where slow slip follows a single regular mode, and in Hikurangi, where it alternates between two, and then apply it unchanged to nine other margins. The transitions provide an independent clock against which we test the response of seismicity and forecast future slow slip.

\section{Physics-Based Filter}
\label{sec:method}

\subsection{Data}
\label{sec:data}

We use daily GNSS position time series from GeoNet for Hikurangi \cite{geonet} and from the Nevada Geodetic Laboratory (NGL) for all other margins \cite{blewitt2018}, including the Japanese stations, which NGL processes from observations of the GEONET network of the Geospatial Information Authority of Japan \cite{sagiya2000}. For each station we use the horizontal component most closely aligned with the dominant trench-perpendicular slip vector of the subduction interface (stations and components in Supporting Information, Table~S2). 

Raw displacement $u(t)$ is corrected for secular tectonic drift via first-order linear detrending, followed by a nonlinear least-squares regression to remove multi-harmonic seasonal loading, primarily hydrological and atmospheric \cite{liu2020} (Supporting Information, Text~S2). Where a great earthquake interrupts the record (2011 Tohoku M9.0 for Boso, 2012 Nicoya M7.6, 2016 Pedernales M7.8 for Ecuador), the record is split at the earthquake and the postseismic transient is removed with a logarithmic afterslip term before detrending; each part is treated as a separate series.

GNSS noise is temporally correlated. The spectral index $\kappa$ of the residuals, estimated with a Lomb-Scargle periodogram \cite{lomb, scargle}, ranges from 0.43 to 1.09 across the 69 series (median 0.77), close to flicker noise (Supporting Information, Text~S2 and Table~S3). In this regime, standard smoothing can fit the correlated noise and create artifacts that mimic tectonic transients \cite{Williams}, which motivates constraining the signal with a physical model instead.

\subsection{Modal Evolution and Fitting}
\label{sec:fitting}

In margins with regular recurrence, such as Cascadia, slow slip can be described by a single mode, corresponding to a constant regional stress. In contrast, the irregular recurrence of margins such as Hikurangi reflects temporal changes in the regional stress, and the interface must be allowed to evolve between the two modes. We represent this evolution with a reduced-order modal model governed by a first-order relaxation ordinary differential equation:
\begin{equation}
\dot \phi = \frac{1-\phi}{\tau}, \qquad u_{\text{mod}} = \phi\, u_{\text{black}} + (1-\phi)\, u_{\text{red}} + v\, t,
\label{eq:relax_ode}
\end{equation}
with a modal weight order parameter $\phi$ and a characteristic relaxation time of the fault interface, $\tau$. In this framework, the system evolves under tectonic loading from the red mode ($\phi=0$) toward the black mode ($\phi=1$), and resets to a small value $\phi_{\text{init}}$ at discrete transitions representing abrupt stress drops on the interface. The transitions are picked from the data (Section~\ref{sec:transitions}), which allows the same two modes to describe margins with differing recurrence times.

To ensure physical continuity, the displacement $u_{\text{mod}}$ for each segment between transitions is calculated relative to the state of the previous segment. Each segment carries seven parameters ($\tau$, two modal time shifts, two modal offsets, the loading rate $v$, and $\phi_{\text{init}}$), which we estimate with Differential Evolution \cite{storn}, a global optimization algorithm, minimizing a multi-penalty objective function $\mathcal{L}$:
\begin{equation}
\mathcal{L} = \frac{1}{n}\sum_{i=1}^{n} (u_{\text{obs},i} - u_{\text{mod},i})^2 + 10 \cdot J + 5 \cdot PTP
\end{equation}
where $J$ and $PTP$ represent penalties for initial synchronization (jump) and peak-to-peak amplitude accuracy, respectively. All parameters are constrained to physically realistic intervals (Supporting Information, Table~S4). Final mean fits are taken from an ensemble of fifteen Differential Evolution runs per segment (Supporting Information, Text~S3).

\subsection{Transition Selection}
\label{sec:transitions}

Determining when a fault ``resets'' its dynamical state is a non-trivial challenge in noisy geodetic data. We pick these transitions from the displacement alone, so that the link with seismicity can be tested without circularity. Each series is first smoothed with a 31-day running median, and a threshold is set as a fixed fraction $f$ of the range between the 5th and 95th percentiles of the displacement, $X = f\,(u_{95} - u_{5})$. A release is counted whenever the smoothed displacement drops by more than $X$ from its previous peak, and it ends at the minimum, once the displacement has recovered by half the threshold. The transition time is the onset of the release, located by a two-segment (bent-line) regression in a window from 120 days before the drop to its end. Where this onset falls after half of the drop, as in some long releases, it is searched again in a window that ends at the half-drop point.

The fraction $f$ is set separately for each margin from the data alone. As $f$ increases, small fluctuations drop out and the median interval between transitions grows until only the slow slip cycles remain, where it levels off. We use the smallest $f$ (between 0.15 and 0.60, in steps of 0.05) at which this plateau is reached (Supporting Information, Text~S4, Fig.~S1, and Table~S5). Boso, Cook Inlet, and Oaxaca never reach a plateau, and for them results are reported at $f = 0.20$, with the full range over $f$ in Table~S5.

\subsection{Phase Space Reconstruction}
\label{sec:phase}

The ensemble mean fits are used to reconstruct the system's phase space through Takens' Embedding Theorem \cite{takens1981}. This method derives delay vectors from the single-valued displacement time series to extract system dynamics that may otherwise be obscured by noise or sensor quality \cite{takens1981, abarbanel1993}:
\begin{equation}
\label{eq:delay_vectors}
\mathbf{Y}(t) = [y(t), y(t - \tau_{\text{delay}}), y(t - 2\tau_{\text{delay}}), \dots, y(t - (m - 1)\tau_{\text{delay}})]
\end{equation}
where $y(t)$ is the observed state at time $t$. The reconstruction parameters, time lag ($\tau_{\text{delay}}$) and embedding dimension ($m$), are optimized for each station.

We determine $\tau_{\text{delay}}$ using the first local minimum of the Average Mutual Information (AMI) function to ensure coordinate independence \cite{fraser1986, abarbanel1993}. To identify the minimum dimension required to represent the phase space, we employ the False Nearest Neighbors (FNN) algorithm \cite{kennel1992, abarbanel1993}. Although the algorithm identifies $m=4$ for most stations, an artifact typical of highly correlated flicker noise, we adopt $m=3$. This choice is physically motivated by the three governing state variables of our thermo-poro-mechanical framework (temperature, pore pressure, and shear stress). Finally, a Principal Component Analysis (PCA) rotation separates the high-variance background trend (PC1) from the planar SSE cycles (PC2 and PC3) \cite{abarbanel1993}.

\section{Filter Calibration and Application}
\label{sec:calibration}

\subsection{One mode: Cascadia}
\label{sec:cascadia}

\begin{figure}[tbhp]\centering
\includegraphics[width=\textwidth]{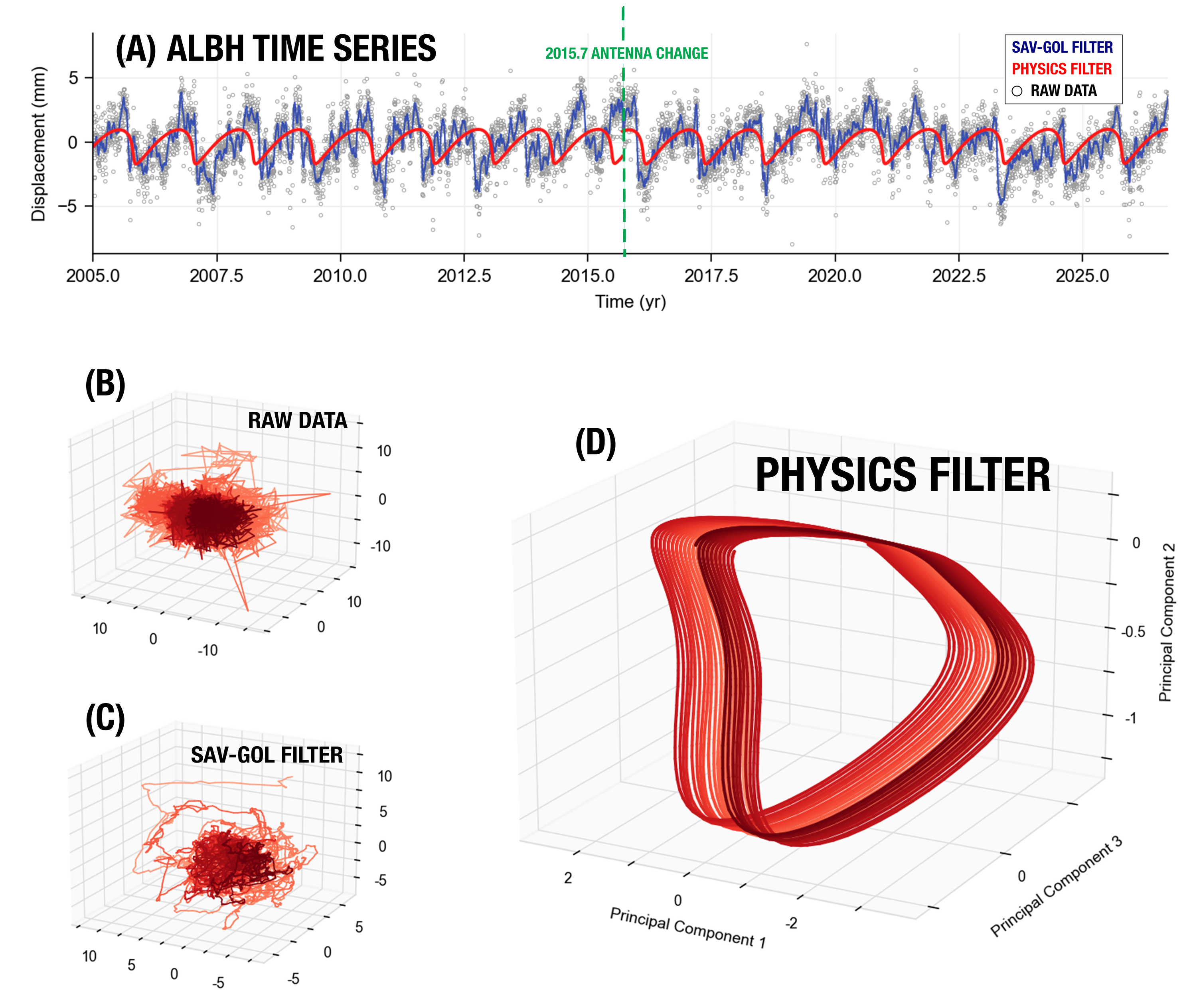}
\caption{\textbf{Calibration with one mode, Cascadia.} A single mode with a cycle of about 1.2~yr describes slow slip at ALBH, and in phase space the physics filter turns the noisy record into one clean loop, whereas the raw data and the Savitzky-Golay filter give tangled trajectories. \textbf{(A)} Displacement at ALBH (points), with the Savitzky-Golay filter (blue) and the single-mode physics filter (red), each with its trend and the offset at the 2015.7 antenna change (dashed line) removed for display. \textbf{(B--D)} Phase spaces of the raw data (B), the Savitzky-Golay filter (C), and the physics filter (D), darker with time.}
\label{fig:cascadia}
\end{figure}

In northern Cascadia, slow slip recurs every $\sim$14 months with little nearby seismicity \cite{dragert, rogers2003}, which tests the filter in its simplest form. A single mode describes the whole record at each of the eight stations, with no transitions and only one step at the documented antenna change of 2015.7 \cite{blewitt2018} (Fig.~\ref{fig:cascadia}); applied to the same records, the transition rule gives a median interval of 0.99~yr (Table~\ref{tab:recurrence}). The single mode settles on a cycle of about 1.2~yr at most stations, matching the observed recurrence, and gives $R^2$ between 0.11 and 0.39 (median 0.19). The fit is lower than in most margins because Cascadia slow slip is small compared with the GNSS noise and its intervals vary by a few months (Supporting Information, Text~S3). The phase space reconstructed from the fit forms a single clean loop, whereas the raw residuals and Savitzky-Golay filter \cite{savgol1964} give tangled trajectories (Fig.~\ref{fig:cascadia}). 

\subsection{Two modes: Hikurangi}
\label{sec:hikurangi}
At the northern Hikurangi margin, slow slip is shallow, irregular, and occurs close to frequent moderate earthquakes \cite{wallace2010, wallace2016}, making it the natural place to calibrate the switching between the two modes.

\begin{figure}[tbhp]\centering
\includegraphics[width=\textwidth]{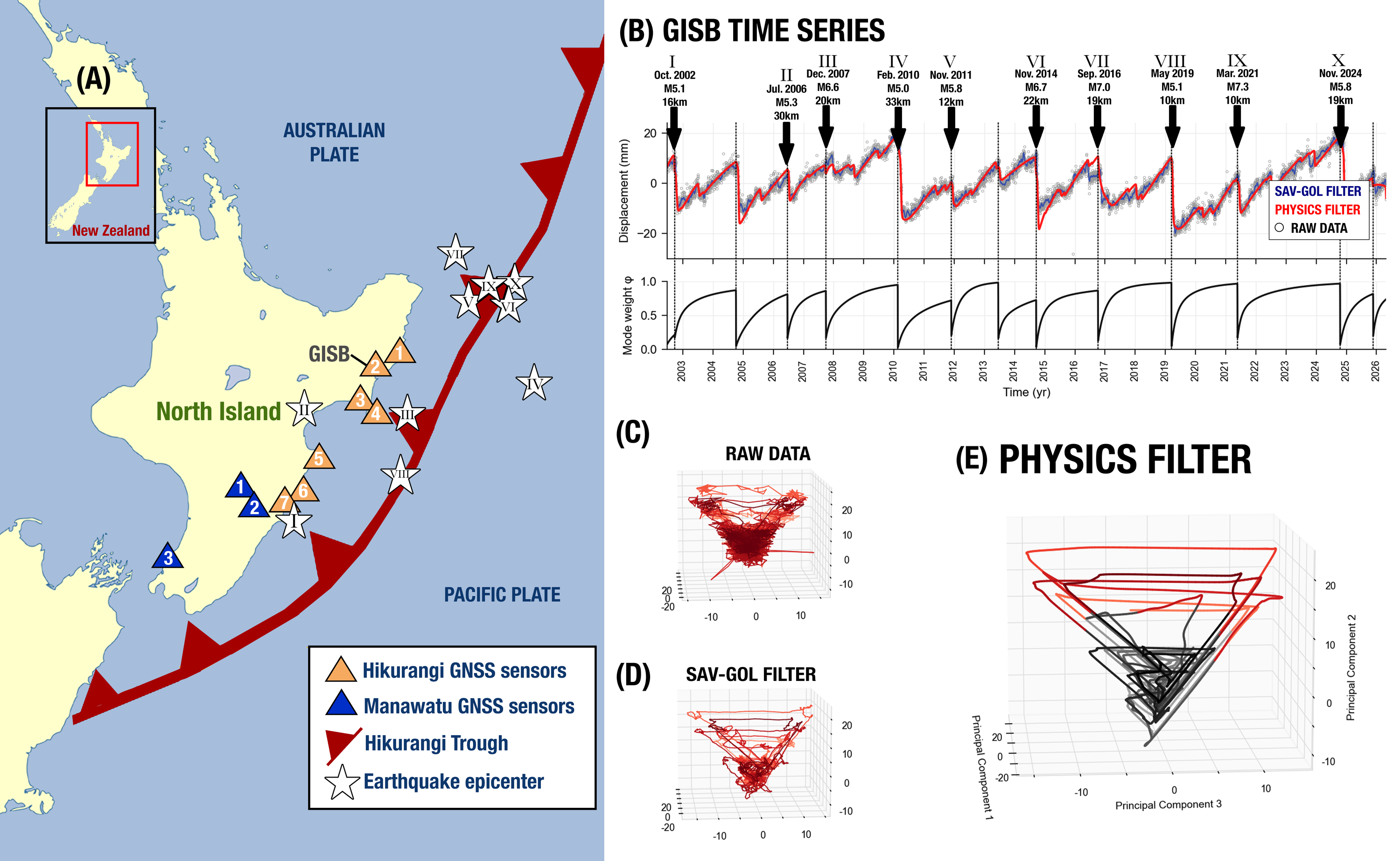}
\caption{\textbf{Calibration with two modes, Hikurangi.} Two modes with transitions picked from the GNSS data describe the irregular slow slip at GISB, and the transitions coincide with nearby M5+ earthquakes. \textbf{(A)} Hikurangi (orange) and Kapiti/Manawatu (blue) GNSS stations, the Hikurangi Trough, and the epicenters of earthquakes I--X. \textbf{(B)} Displacement at GISB (points), with the Savitzky-Golay filter (blue), the mean of the fifteen-run physics filter (red), and the modal weight $\phi$ below. Dotted lines mark the GNSS-picked transitions. Arrows mark the largest shallow ($<$60~km) M5+ earthquake within 300~km of GISB near each transition (USGS catalog), within 60 days except III and IX (about 80 days); transitions without an arrow have no such earthquake. \textbf{(C--E)} Phase spaces of the raw data (C), the Savitzky-Golay filter (D), and the physics filter (E), viewed along PC1. In (E), the trajectory is red during large cycles and black during small ones, matching the amplitudes of the red and black modes (Supporting Information, Text~S5).}
\label{fig:hikurangi}
\end{figure}

With transitions picked from the displacement alone ($f = 0.30$), the two-mode model fits all seven stations (median $R^2 = 0.83$, from 0.75 at PAWA to 0.90 at GISB and CNST; Fig.~\ref{fig:hikurangi}), and the median interval of 1.80~yr matches the 1--2-yr recurrence of the Gisborne SSEs \cite{wallace2010, wallace2016}. 

The transitions also align with nearby earthquakes. Eight of the nine M5+ earthquakes that produced a displacement jump at GISB fall within 120 days of a GNSS-picked transition, and across all seven stations, 59 of the 72 transitions have a shallow M5+ earthquake within 300~km and 60 days. Both are well above what transitions placed at random times would give, 3.2 and 42 respectively ($p = 0.007$ and $p = 0.001$; Supporting Information, Table~S6).

The phase space reconstructed from the fit at GISB shows a clean larger outer loop and a smaller inner loop, with the amplitudes of the red and black modes, whereas the raw residuals give a tangled trajectory and the Savitzky-Golay filter a much noisier version (Fig.~\ref{fig:hikurangi}). The irregular slow slip of Hikurangi is therefore well described by two physical modes and the transitions between them.

\subsection{Nine Other Margins}
\label{sec:margins}

We apply the same two modes, transition rule, optimization, and phase space reconstruction to nine other margins: Kapiti/Manawatu, Boso, the Bungo Channel, Yaeyama, Cook Inlet, Nicoya, Guerrero, Oaxaca, and Manta (Table~\ref{tab:recurrence}). Nothing is tuned to the margin except the threshold fraction $f$, which is itself set by the data (Section~\ref{sec:transitions}).

The transitions recover the published slow slip recurrence across more than an order of magnitude, from half a year in Yaeyama to more than six years in the Bungo Channel (Table~\ref{tab:recurrence}). In six of the seven margins with both a stable threshold and a published recurrence, the recurrence from the transitions lies within 15\% of the published range, and the two are strongly correlated (0.99 on log recurrence, median difference 13\%). Boso, Cook Inlet, and Oaxaca never reach a stable threshold, and their intervals depend on $f$.

\begin{table}[tbhp]\centering\small
\caption{Margins, slow slip depth, and recurrence from the GNSS-picked transitions compared with the published recurrence. Data: median interval between transitions at the threshold; none = no stable threshold, range or value at $f = 0.20$ in parentheses. Stations in Supporting Information, Table~S2.}
\label{tab:recurrence}
\resizebox{\textwidth}{!}{%
\begin{tabular}{lcccl}
\hline
Margin & SSE depth & Stations & Recurrence, data & Recurrence, published \\
\hline
Cascadia & deep, 25--45 km & 8 & 0.99 yr & $\sim$14 months \cite{dragert, rogers2003} \\
Hikurangi & shallow, $<$15 km & 7 & 1.80 yr & 1--2 yr \cite{wallace2010} \\
Kapiti/Manawatu & deep, 25--50 km & 3 & 5.44 yr & $\sim$5 yr \cite{wallace2010} \\
Boso & shallow, 10--30 km & 8 & none (0.6--4.4 yr) & 4--6 yr \cite{ozawa2007, hirose2012} \\
Bungo Channel & deep, 25--45 km & 8 & 6.44 yr & 6--7 yr \cite{hirose2005} \\
Yaeyama & deep, 25--40 km & 3 & 0.57 yr & $\sim$0.5 yr \cite{heki2008} \\
Cook Inlet & deep & 4 & none (1.9 yr) & $\sim$decade \cite{ohta2006} \\
Nicoya & 10--40 km & 5 & 1.52 yr & 1.5--2 yr \cite{dixon2014} \\
Guerrero & deep & 3 & 4.04 yr & $\sim$4 yr \cite{radiguet2012} \\
Oaxaca & deep & 3 & none (2.4 yr) & 1--2 yr \cite{graham2016} \\
Manta (Ecuador) & shallow & 2 & 0.53 yr & irregular \cite{vallee2013} \\
\hline
\end{tabular}}
\end{table}

\begin{figure}[p]\centering
\includegraphics[width=\textwidth,height=0.72\textheight,keepaspectratio]{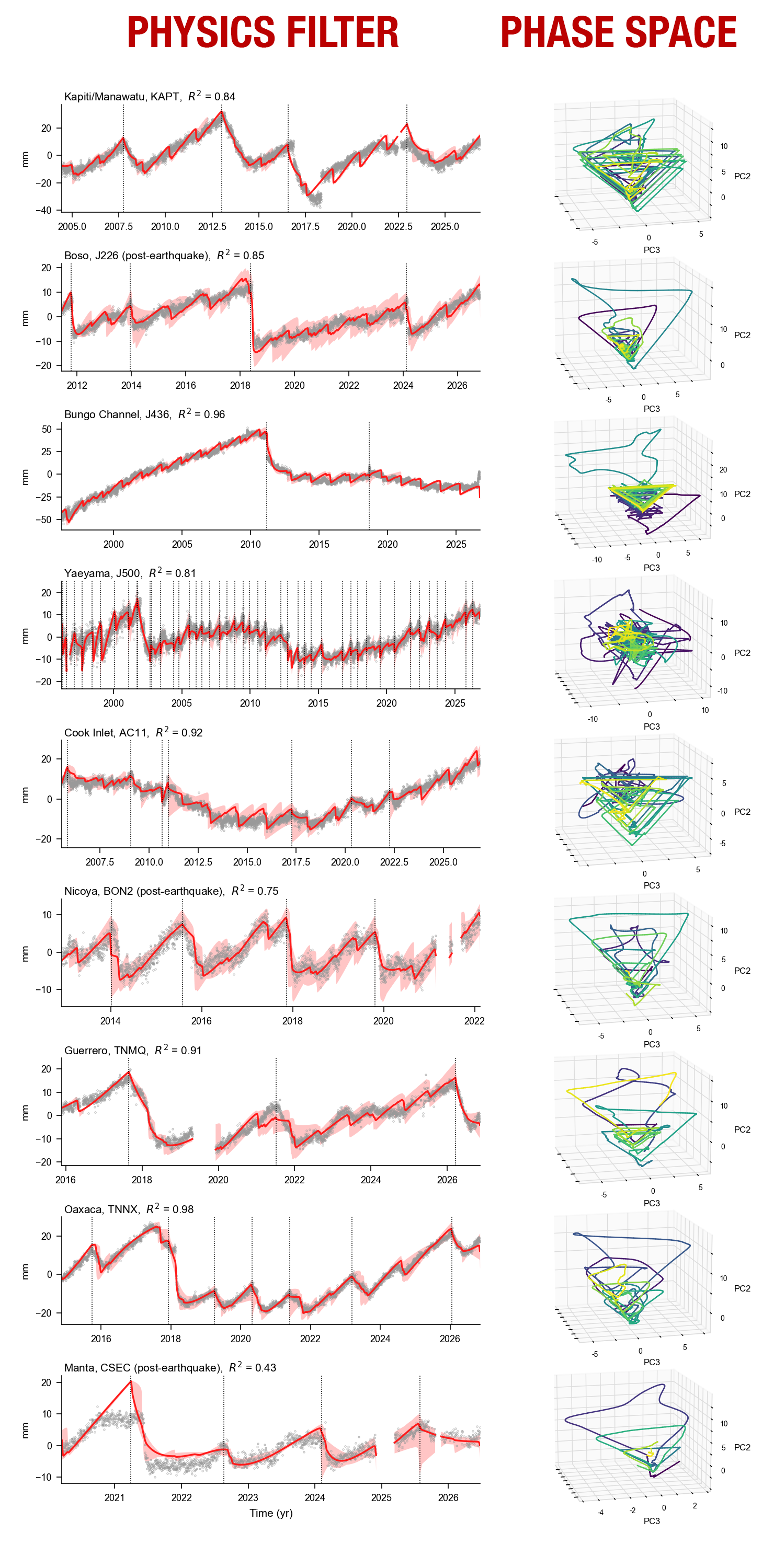}
\caption{\textbf{The same two modes in nine other margins.} The best-fitting series of each margin, with its $R^2$. \textbf{(Left)} Displacement (gray points), mean of the fifteen-run two-mode fit (red) with the range of the fifteen runs (shaded), and the GNSS-picked transitions (dotted lines); gaps in the record are left blank. \textbf{(Right)} Phase space of the fit, viewed along PC1 and colored by time from purple (early) to yellow (late). Every station of each margin is shown in Supporting Information, Figs.~S2--S12.}
\label{fig:fits}
\end{figure}

The fits are good in most margins and weaker in Nicoya and Manta, where the slow slip signal is small relative to the noise. The best-fitting station of each margin is shown in Fig.~\ref{fig:fits}, every station in Supporting Information, Figs.~S2--S12, and its $R^2$ in Table~S12. All tested locations, with their phase spaces and forecasts, are also on the Slow Slip Atlas website (Open Research Section).

To test whether the fits depend on the picked transitions, we refit every station with a single set of physics parameters shared by all its cycles, at the GNSS-picked transitions and at random ones (Supporting Information, Text~S6). The picked transitions give the better fit in 80\% of comparisons over 69 series (median $R^2$ 0.63 against 0.49; Supporting Information, Fig.~S14 and Table~S7). The fit therefore depends on where the transitions fall, which shows that the physical model resolves real resets of the slip cycle rather than fitting noise, and it locates them to within about two months, as shifting every transition by up to four months lowers $R^2$ in 69\% of the series ($p < 0.001$) whereas shifts of up to one month do not (Supporting Information, Text~S6).

\section{Slow Slip Depth and Brittle Earthquakes}
\label{sec:seis}

The dehydration-driven instability produces aseismic slip, and whether that slip triggers ordinary earthquakes depends on what surrounds the slipping patch. At shallow depth, roughly above 20--30~km in the margins studied here, the patch is bordered by cooler, brittle parts of the interface and upper plate, so the stress released by each cycle is transferred to material that can fail seismically. At greater depth the patch is bordered by hotter, ductile material, and the same stress transfer appears as tremor and low-frequency earthquakes instead \cite{obara2002, rogers2003, obarakato2016, elyousfi2026}. Brittle seismicity should therefore rise at the transitions where slow slip is shallow and not where it is deep. With transitions picked the same way in every margin and without any catalog, this can be tested directly.

For each margin we compare the rate of declustered earthquakes \cite{gardner1974} during slow slip releases (from the onset of each release to the lowest point of its displacement drop) with the rate between releases. The primary tests use near-station brittle earthquakes, shallower than 30~km and within 50~km of a station, at the magnitude of completeness $M_c$ \cite{wiemer2000}, and, where the slow slip patch is mapped, earthquakes on the patch. Significance is assessed by shifting all release windows of a margin together to random times (Supporting Information, Text~S7).

\begin{figure}[tbhp]\centering
\includegraphics[width=\textwidth]{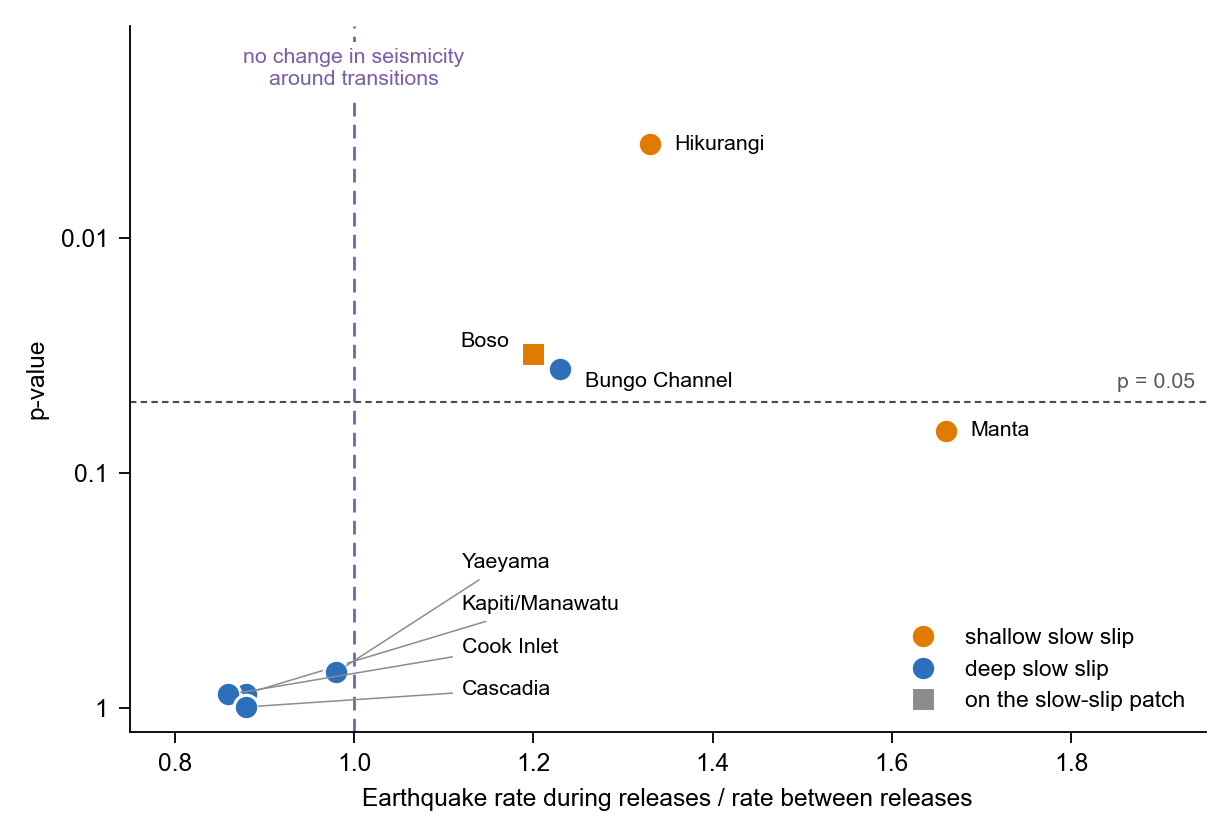}
\caption{\textbf{Earthquake response to slow slip releases by depth.} Brittle earthquakes become more frequent during releases where slow slip is shallow, on the brittle part of the interface, and show no increase where slow slip is deep, on the ductile part. Each symbol is the rate of declustered earthquakes during releases divided by the rate between releases (horizontal axis) against its $p$-value (vertical axis, smaller values higher). Orange symbols are margins with shallow slow slip and blue symbols are margins with deep slow slip. Circles count earthquakes near the stations, and the square counts earthquakes on the mapped slow slip patch of Boso. The $p$-value is the fraction of 1,000 trials, each moving every release window of a margin by the same random time, that give a ratio at least as high as observed. The dashed vertical line at 1 marks no change in seismicity, and the dashed horizontal line marks $p = 0.05$.}
\label{fig:depth}
\end{figure}

The seismic response follows the depth of slow slip (Fig.~\ref{fig:depth}; Supporting Information, Tables~S8 and S9). In Hikurangi, near-station earthquakes are 1.33 times more frequent inside release windows ($p = 0.004$), and earthquakes on the slow slip patch are 1.24 times more frequent ($M \ge 3$, $p = 0.013$). In Boso, using the independent JMA catalog, earthquakes on the slow slip patch are 1.20 times more frequent during releases ($p = 0.032$; Supporting Information, Table~S10). In Manta, near-station earthquakes are 1.7 times more frequent during releases ($p = 0.07$) and 2.9 times more frequent within 30 days of a transition ($p = 0.007$), consistent with the swarms reported there \cite{vallee2013}, although based on few events.

Where slow slip is deep, brittle seismicity does not respond, with rate ratios of 0.98 in Yaeyama, 0.86 in Cook Inlet, and 0.88 in Cascadia, and at most a weak increase in the Bungo Channel (1.23, $p = 0.04$). Kapiti/Manawatu gives the most direct comparison, because it is recorded by the same catalog at the same magnitude of completeness as Hikurangi. Near its stations, brittle earthquakes are not more frequent during the deep releases (0.88, $p = 0.87$), whereas they are 1.33 times more frequent during the shallow Hikurangi releases next to it. The deep margins respond instead in tremor and low-frequency earthquakes. In the Bungo Channel, JMA low-frequency events rise by 1.7--1.9 during releases ($p \le 0.03$), and in Cascadia tremor rises during every release at all eight stations (1.7--3.8; Supporting Information, Fig.~S13). Nicoya, Guerrero, and Oaxaca have too few catalog earthquakes near the stations to test.

\section{Forecasting Displacement}
\label{sec:forecast}

Forecasting slow slip requires predicting both the timing of the next release and the displacement it produces. In GNSS records, this signal is obscured by correlated noise with an amplitude comparable to that of smaller events, and filters that do not account for the dynamics of the cycle either retain this noise or weaken the release itself. If the physics filter isolates the deterministic component of the cycle, forecasts made from it should outperform those made from the unfiltered residuals, from a Savitzky-Golay filter, or from an extrapolation of the recent linear trend.

We test this by forecasting each input in the same way. The phase space of each series is reconstructed (Section~\ref{sec:phase}), and the current state is projected forward along the paths of its nearest past analogs with a local linear K-Nearest Neighbors method \cite{fan2021} (Supporting Information, Text~S8). Forecasts start every 10 days from 100 days before each of the two most recent transitions at every station and run one year. At every start the physics filter is refitted using only the data available at that time, so no future information enters the forecast. The trend of the previous 90 days is extrapolated as a fourth baseline.

\begin{figure}[p]\centering
\includegraphics[width=\textwidth,height=0.72\textheight,keepaspectratio]{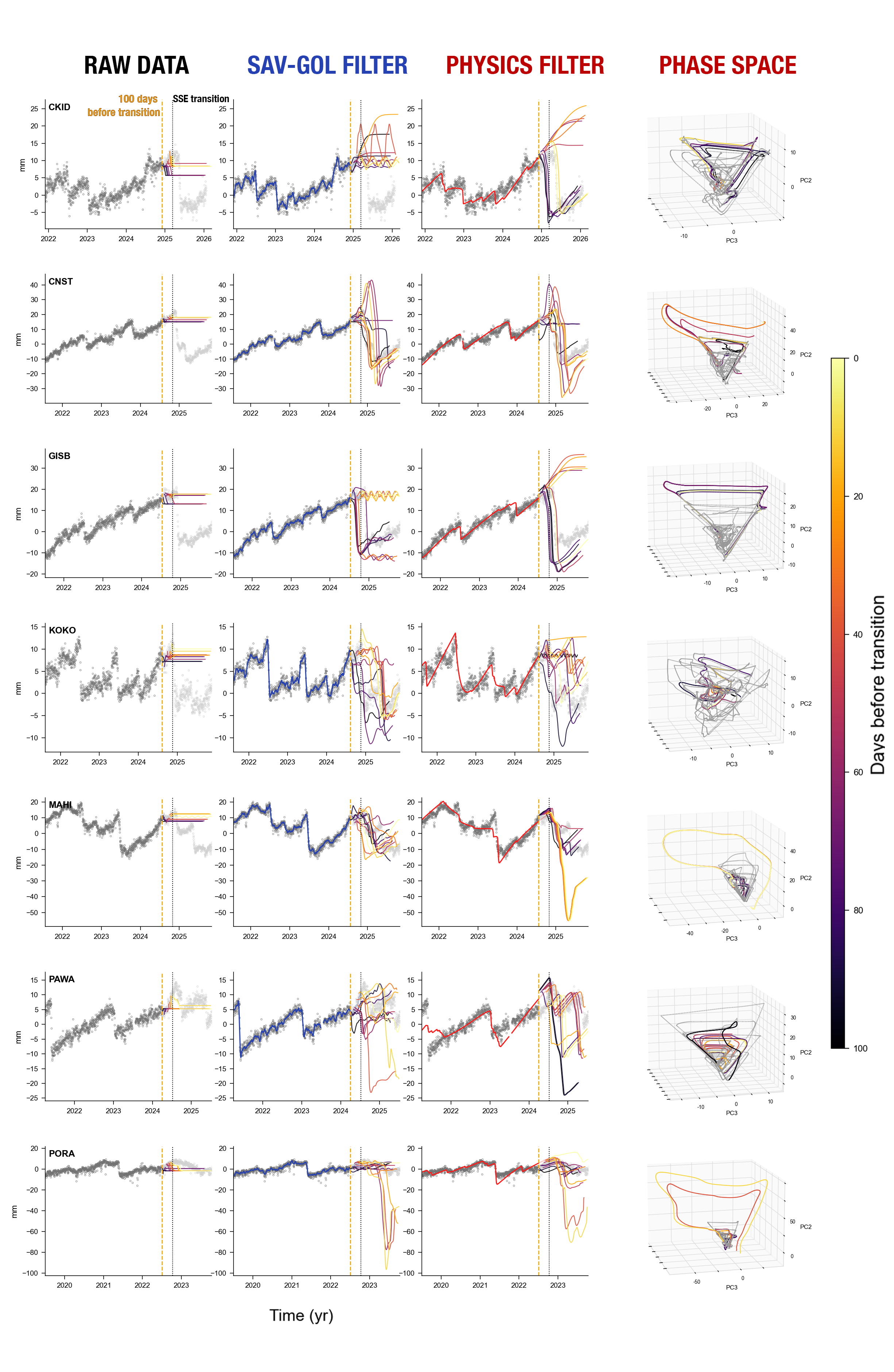}
\caption{\textbf{Forecasts at every Hikurangi station.} Each row is one station and its most recent transition. Columns show the raw residuals, the Savitzky-Golay filter (blue), the physics filter (red), and the phase space of the physics filter. One-year forecasts are issued every 10 days from 100 days before the transition (orange dashed line) to the transition itself (black dotted line), colored by the number of days before the transition at which they are issued. In the phase space, the history of the physics filter is gray and the forecasts are colored as in the time series. The raw-data forecasts stay nearly flat, whereas the Savitzky-Golay and physics-filter forecasts contain a release, and the physics-filter forecasts keep the amplitude of the observed cycle more often.}
\label{fig:forecastsNZ}
\end{figure}

\begin{figure}[p]\centering
\includegraphics[width=\textwidth,height=0.72\textheight,keepaspectratio]{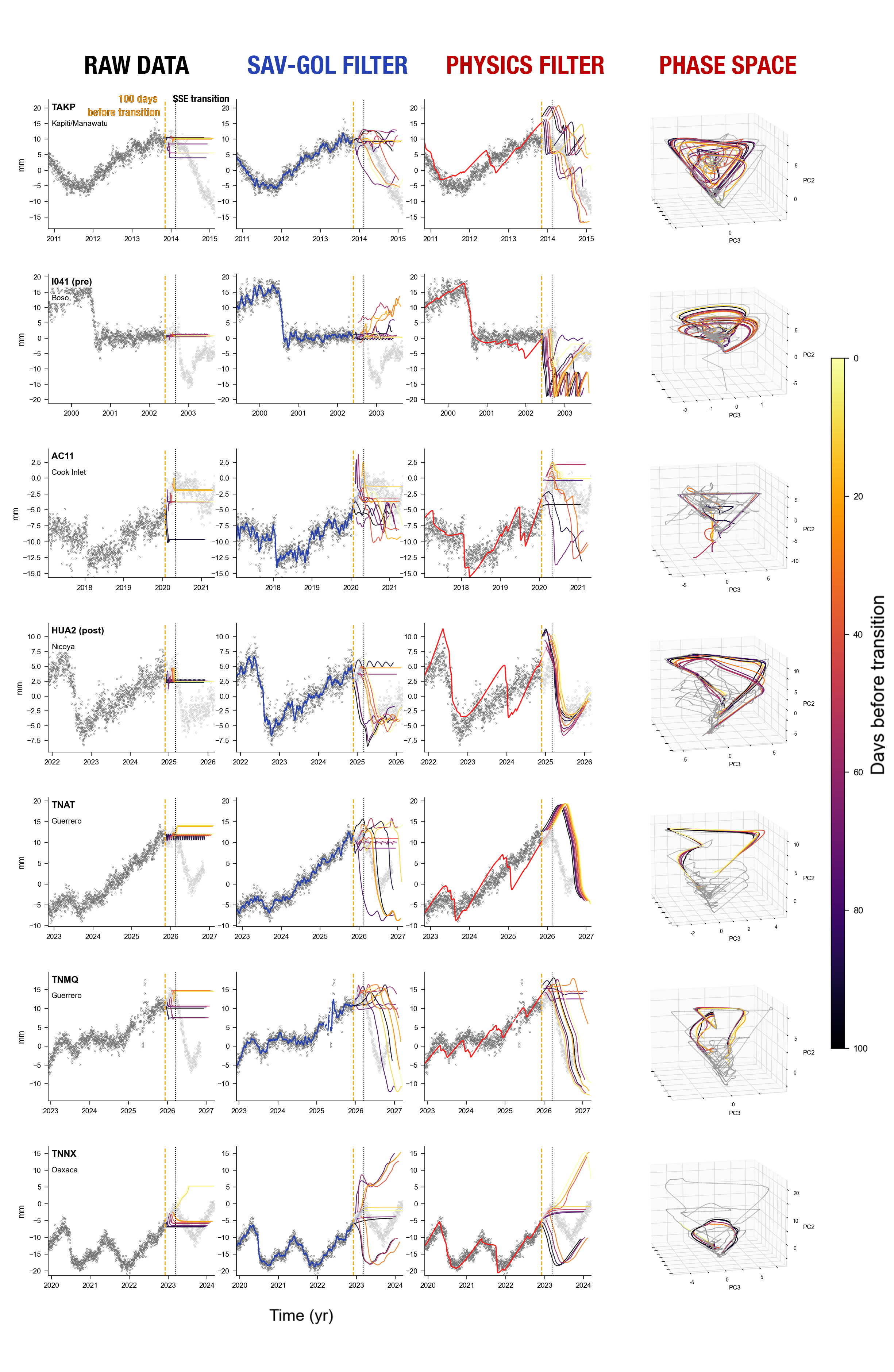}
\caption{\textbf{Forecasts in other margins.} At several stations outside Hikurangi, the physics-filter forecasts contain a release of about the observed size near the time of the transition, whereas the raw-data forecasts stay nearly flat. Each row is one station and one transition, at TAKP (Kapiti/Manawatu, 2014), I041 (Boso, before 2011), AC11 (Cook Inlet, 2020), HUA2 (Nicoya, after 2012), TNAT and TNMQ (Guerrero, 2026), and TNNX (Oaxaca, 2023). Columns show the raw residuals, the Savitzky-Golay filter (blue), the physics filter (red), and the phase space of the physics filter. One-year forecasts are issued every 10 days from 100 days before the transition (orange dashed line) to the transition (black dotted line), colored by the number of days before the transition at which they are issued, and in the phase space the history of the physics filter is gray. I041, HUA2, TNAT, and TNMQ show the clearest releases, and skill varies more from station to station than in Hikurangi (Supporting Information, Table~S11).}
\label{fig:forecasts_other}
\end{figure}

The simpler inputs each fail in a different way (Table~\ref{tab:forecast}; Figs.~\ref{fig:forecastsNZ} and \ref{fig:forecasts_other}). Forecasts from the raw data barely move, as the noise hides the cycle from the nearest-neighbor search, and never contain a release. The recent trend points the wrong way after each transition, when the displacement reverses as the interface reloads, and predicts the direction of displacement 6--12 months ahead in only 22--28\% of Hikurangi forecasts. The Savitzky-Golay filter cannot separate the release from the noise and smooths both, so its forecasts underestimate the amplitude of the cycle by more than half and contain a realistic release in only about a third of cases.

The physics filter avoids both problems, as it replaces the noise with the shape of the cycle itself rather than smoothing the two together. Its forecasts reproduce nearly twice the amplitude of the Savitzky-Golay forecasts, contain a realistic release more often (Table~\ref{tab:forecast}), and have a cycle length closer to the past recurrence of the station in 69\% of series (Supporting Information, Table~S13). In Hikurangi, they predict the direction of displacement 6--12 months ahead in 60\% of cases, recover a median 86\% of each observed release, against 68\% for the Savitzky-Golay filter and 2\% for the raw data, and carry information about the following year that the raw-data and trend forecasts lack (Supporting Information, Text~S8 and Table~S11).

\begin{table}[tbhp]\centering\small
\caption{\textbf{Forecast comparison.} Medians over the one-year forecasts of 61 series, all margins except Cascadia (Supporting Information, Text~S8 and Table~S13). \textit{Amplitude ratio} is the peak-to-peak displacement of the forecast divided by that of the observed displacement over the same year (1 = matches the observed amplitude; values below 1 underestimate it). \textit{Release detected} is the fraction of forecasts in which the largest 60-day drop is at least half the observed release. \textit{Release timing} is the fraction in which that drop also falls within 90 days of the observed transition.}
\label{tab:forecast}
\begin{tabular}{lccc}
\hline
Input & Amplitude ratio & Release detected & Release timing \\
\hline
Raw data & 0.12 & 0\% & 0\% \\
Savitzky-Golay filter & 0.43 & 36\% & 18\% \\
Physics filter & 0.82 & 50\% & 27\% \\
\hline
\end{tabular}
\end{table}

What remains uncertain is the exact date of each release. The root-mean-square error (RMSE) penalizes this heavily, as a release of the right size placed a few weeks early or late is offset from the data along its whole length, so the error grows with the amplitude of the forecast and nearly flat forecasts score best (Supporting Information, Text~S8). Table~\ref{tab:forecast} therefore scores forecasts on the properties of the cycle rather than on RMSE, and on timing too the physics filter does better than the Savitzky-Golay filter in 51\% of series and worse in 31\% ($p = 0.02$). The date of each reset depends on stress changes outside the slipping patch, which a single station does not record.

How much a single station can resolve also depends on its record. Hikurangi, with frequent cycles and a large signal, is where a single station carries the most information. In the other margins, individual stations give clean forecasts (Fig.~\ref{fig:forecasts_other}), but skill varies more from station to station, and it grows with the number of cycles a station has recorded, which gives the forecast more past analogs to follow (Supporting Information, Text~S8).

\section{Discussion}
\label{sec:discussion}

A single thermo-poro-mechanical model, with the same two modes everywhere and transitions picked from the data alone, describes slow slip in margins whose recurrence ranges from half a year to more than six years. The filter thus acts as a physical clock for each margin. Through the $Gr$ dependence of the limit cycle, the observed recurrence reflects the balance between heat generation and diffusion on the interface, and longer intervals are predicted to release more slip. This clock is not simply a good fit. When a single physical cycle shape must repeat at every transition of a station, it fits the displacement better at the picked transitions than at random ones.

The earthquake response follows depth, consistent with an aseismic instability whose seismic expression depends on whether the surrounding interface is brittle. This agrees with the known association of shallow SSEs with swarms \cite{delahaye2009, vallee2013, hirose2012} and of deep SSEs with tremor \cite{rogers2003, obara2002}. Here, however, both emerge from one catalog-independent analysis, and the sharpest contrast comes from two neighboring margins observed with the same catalog, Hikurangi and Kapiti/Manawatu. Our rate increases are smaller than the largest in the global compilation of \citeA{dascher2024}, as expected when every transition picked by a fixed rule is used rather than selected large events. In Hikurangi, the transitions also coincide with nearby M5+ earthquakes, as \citeA{part3} predicted from the stress drops that return the interface to its fundamental mode.

The same physics explains what the forecasts can and cannot do. Between resets the interface loads predictably, and the filtered phase space captures this loading and the release that ends it, whereas the reset itself is set by stress changes outside the slipping patch. Hikurangi, where many cycles, clean signals, and transitions marked by nearby earthquakes come together, shows how much of the cycle a single station can resolve, and combining stations that sample the same interface is the natural way to constrain the timing of each reset.

Several limits remain. Boso, Cook Inlet, and Oaxaca have no stable threshold, and in Boso the recurrence changed after 2011. In Cascadia, the single mode captures the timing of slow slip but only a modest part of the variance, because slow slip there is small relative to the noise. Three margins have too few catalog earthquakes to test.

The missing information is the coupling along the interface. A graph neural network linking neighboring stations, together with a modal weight $\phi$ that evolves through the history of each margin rather than resetting to the same state, would let the physical clock account for stress interactions between segments, and test how slow slip connects to the earthquakes that reset it.

\section{Conclusions}

A thermo-poro-mechanical model of dehydration-driven slow slip, used as a filter with the same two modes everywhere and with transitions picked from GNSS alone, describes slow slip in eleven subduction margins and recovers the published recurrence where it is stable. Cascadia behaves as a single regular mode, and Hikurangi requires two, with transitions that coincide with nearby earthquakes. Where slow slip is shallow, brittle seismicity rises at the transitions; where it is deep, it does not, and tremor and low-frequency earthquakes rise instead. In Hikurangi, forecasts from the filtered phase space anticipate the release and reloading of the following year, and across margins the forecasts keep the amplitude and recurrence of the cycle better than a smoothing filter, though not its timing, which combining stations that sample the same interface could improve. These results indicate that the thermo-poro-mechanical framework captures the physics governing slow slip across subduction zones and identifies where slow slip is coupled to seismicity.

\section*{Open Research Section}
All geodetic and seismic data utilized in this study are publicly available: GeoNet (\url{https://www.geonet.org.nz/}) \cite{geonet}, the Nevada Geodetic Laboratory, including stations of the GSI GEONET network (\url{https://geodesy.unr.edu/}) \cite{blewitt2018}, the USGS ComCat and FDSN services \cite{usgs}, the JMA unified hypocenter catalog (\url{https://www.data.jma.go.jp/eqev/data/bulletin/hypo_e.html}), the ISC bulletin \cite{isc2025}, and the PNSN tremor catalog \cite{wech2010}. Plate boundaries are from \citeA{bird2003} and coastlines from Natural Earth (\url{https://www.naturalearthdata.com/}).

The code is archived on Zenodo \cite{keane2026code} and available at \url{https://github.com/vkeane29/slow-slip-physics-filter} (Supporting Information, Text~S9). The cleaned GNSS series, model fits, and forecasts are archived on Zenodo \cite{keane2026data}. The fits, phase spaces, and forecasts for all tested locations are shown on the Slow Slip Atlas website (\url{https://vkeane29.github.io/Slow-Slip-Atlas/}), archived at \citeA{keane2026atlas}. The computational pipeline is implemented in Python, using Pandas, NumPy, SciPy, scikit-learn, and Matplotlib.

\subsection*{Use of AI Tools}
Gemini (Google) was used for editing and debugging the analysis code. Claude (Anthropic) was used for editing and running analysis code. The authors reviewed all AI-assisted content and take full responsibility for the content of this manuscript.

\section*{Conflict of Interest disclosure}
The authors declare there are no conflicts of interest for this manuscript.

\acknowledgments
This work was supported by the U.S. National Science Foundation (NSF Projects CMMI-2042325 and 2332069).
M. Veveakis and T. Poulet created the multi-physical model. V. Keane, under the mentorship of M. Veveakis, performed all data processing, transition detection, physics-based fitting, seismicity, and forecasting analyses. V. Keane and M. Veveakis wrote the manuscript with input from T. Poulet.

\nocite{tee2006, broomhead1986, hayes2018}
\bibliography{citations}

\clearpage


\section*{Supplementary material}

# Supporting Information for “Isolating Predictable Subduction Dynamics from Noise using Physics-Based Filtering”


**Victoria Keane[1], Thomas Poulet[2], Manolis Veveakis[1]**

[1]Department of Civil and Environmental Engineering, Duke University, Durham, NC 27708, USA
[2]Earth Process Models, CSIRO, Kensington, WA 6151, Australia


## Contents of this file

1. Text S1 to S9
2. Figures S1 to S14
3. Tables S1 to S13

## Introduction

This Supporting Information provides the extended methods and additional results that support the main article. Text S1 describes how the red and black mode displacement kernels are derived from the numerical solutions of the coupled thermo-poro-mechanical PDE system, and the $Gr$ sweep (Table S1). Text S2 covers the GNSS data, detrending, and spectral noise analysis (stations in Table S2, noise statistics in Table S3). Text S3 gives the parameter bounds (Table S4), the fitting ensemble, and the details of the Cascadia single-mode fit. Text S4 describes the data-only transition threshold (Fig. S1, Table S5), Text S5 the phase space reconstruction, and Text S6 the overfitting controls (Fig. S14, Table S7). Text S7 gives the details and additional results of the seismicity tests (Tables S6 and S8–S10, Fig. S13), Text S8 the displacement forecasts (Tables S11 and S13), and Text S9 the code and website. Figures S2 to S12 show the fits at every station of each margin, and Table S12 their $R^2$.

## Text S1. Strain File Derivation and $Gr$ Sweep

The underlying modes are derived from strain rates $\dot{\epsilon}$ stored in matrices pre-computed via a numerical PDE solver of the governing system (main text, Eqs. 1–2). The 1D thermo-poro-mechanical system is solved utilizing a rational spectral collocation method (Tee & Trefethen, 2006). The spatial domain across the shear zone is discretized using 17 adaptively transformed Chebyshev grid points ($N = 16$) to accurately capture the steep gradients generated by localized frictional heating. Exploiting fault symmetry, the system is solved on the half-space $[0, H]$ with Neumann boundary conditions enforced at the fault center. Time integration is performed using a stiff ordinary differential equation solver with a relative tolerance of $10^{-4}$ to accommodate the highly nonlinear reaction kinetics.

These numerical solutions yield distinct limit cycles depending on the prescribed Gruntfest number ($Gr$) (Alevizos et al., 2014; Veveakis et al., 2014). The fundamental, diffusion-dominated state (the red mode, lower $Gr$) exhibits higher displacement and strain amplitudes over a longer $\sim$2-year recurrence period, accompanied by broad temperature oscillations ranging from $270^\circ$C to $600^\circ$C. In contrast, the generation-dominated state (the black mode, higher $Gr$) is characterized by localized, lower-amplitude strain pulses on a faster cycle, with tighter temperature fluctuations between $330^\circ$C and $500^\circ$C. The resulting discrete strain rate arrays, $\dot{\epsilon}(z, t')$, are then spatially and temporally integrated

Corresponding author: Victoria Keane, victoria.keane@duke.edu

to produce the continuous displacement kernels:

$$u(t) = \int_0^t \left( \int_{-H}^{H} \dot{\epsilon}(z, t') dz \right) dt' \tag{S1}$$

where $H$ is the half-width of the shear zone. These resulting physical pulses are subsequently interpolated to match the daily sampling rate of the GNSS sensor network for the modal optimization pipeline.

The same solver is used for the sweep of $Gr$ at two Lewis numbers ($Le = 5$ and 7) in the main text, with all other parameters at the values of Poulet et al. (2014). The recurrence period and the displacement step per cycle are listed in Table S1. Below $Gr \approx 8 \times 10^{-7}$ the interface creeps steadily; above it, both period and step decrease steadily with $Gr$. The $Gr$ values quoted here and in the main text follow the scaling of the numerical solver and differ in magnitude from the modified Gruntfest number of Poulet et al. (2014), whose critical value is $\approx 1.3 \times 10^{-9}$; the two modes correspond to the GISB 1 and GISB 2 solutions of Poulet et al. (2014) (their Table 3), which differ only in the applied shear and normal stresses. Through the normal stress, the two modes also differ in Lewis number ($Le = 5$ for the red mode and $Le = 7$ for the black mode). The solver kernels release 30.6 mm (red) and 13.2 mm (black) per cycle; the amplitudes quoted in the main text ($\sim$25 and $\sim$10 mm) are those of Poulet et al. (2014), and the amplitude of each mode is fixed by its kernel, so the fit adjusts the cycle through the modal weight $\phi$, the time shifts and offsets of the two kernels, and the loading rate (Table S4).

## Text S2. GNSS Data, Detrending, and Spectral Noise Analysis

Daily positions are from GeoNet for the Hikurangi stations and from the Nevada Geodetic Laboratory (IGS20 solutions) for all other stations, including Kapiti/Manawatu and the Japanese GEONET stations. The stations of each margin, the record used, and the earthquakes at which records are split are listed in Table S2. To account for periodic environmental loading (Liu et al., 2020), we utilize a nonlinear least-squares regression to model the seasonal components:

$$u_{seasonal}(t) = \sum_{k=1}^{2} a_k \sin(2\pi f_k t + p_k) \tag{S2}$$

where $f_1 = 1.0\,\mathrm{yr}^{-1}$ (annual) and $f_2 = 2.0\,\mathrm{yr}^{-1}$ (semi-annual). The amplitudes $a_k$ and phases $p_k$ are optimized per station. The long-term secular velocity, $u_{trend}$, is modeled as a linear function of time:

$$u_{trend}(t) = vt + b \tag{S3}$$

where $v$ is the constant inter-seismic velocity and $b$ is the intercept. The cleaned residuals, $u_{clean} = u_{raw} - u_{trend} - u_{seasonal}$, are then subjected to spectral analysis.

For records interrupted by a great earthquake (Boso 2011.19, Nicoya 2012.68, Ecuador 2016.30), the record is split at the event and the post-event part is corrected with an additional logarithmic afterslip term, $a \ln(1 + (t - t_{eq})/c)$, fitted together with the trend and seasonal terms. For Kapiti/Manawatu, whose stations recorded the 2016 Kaikōura M7.8 earthquake and equipment changes, the offsets at earthquakes and equipment changes listed by NGL are also estimated and removed, together with daily positions more than five median absolute deviations from a 31-day running median.

The spectral index, $\kappa$, is derived from the Power Spectral Density (PSD) estimated via a Lomb-Scargle periodogram, which is robust against the unevenly sampled gaps common in daily geodetic observations (Lomb, 1976; Scargle, 1982). We fit a power law in log-log space:

$$\ln(PSD(f)) = -\kappa \ln(f) + C \tag{S4}$$

where $f$ is the frequency. The resulting $\kappa$ values ($0.78 \leq \kappa \leq 0.96$ in Hikurangi, $0.43 \leq \kappa \leq 1.09$ over all 69 series, median 0.77) confirm a persistent non-white noise regime (Table S3). Consequently, any observed transient must be reconciled with our deterministic physical framework to verify its tectonic origin.

## Text S3. Modal Optimization and the Cascadia Fit

The seven parameters of each segment and their bounds are listed in Table S4, and the same bounds are used in every margin. The ensemble has fifteen Differential Evolution runs per segment, each with a different random seed; the transitions and threshold fractions do not depend on the ensemble size. When a forecast is issued, the segment still open at that time is refitted with fifteen runs using only the data available then.

For Cascadia, the single mode is fitted as $u(t) = A\,k(s(t-t_0)+h)+v(t-t_0)+c$, with $k$ the periodic kernel of the ALBH solution of Poulet et al. (2014), an amplitude $A$, a time scale $s$ that sets the period, a phase $h$, a trend $v$, and an offset $c$, plus a step in phase and level at the documented antenna change of 2015.7 (NGL station log). Per-station $R^2$ is given in Table S12. Without the step, $R^2$ falls to a median of 0.07. A step placed freely at each station lands at scattered times and is not used, although at ALBH it falls at 2003.64, close to the October 2003 GPS jump for which Poulet et al. (2014) also shifted their fit. The choice of cycle shape does not matter: with the period free, the ALBH kernel, the black mode, and the red mode give median $R^2$ of 0.19, 0.18, and 0.18, all with a cycle of $\sim$1.2 yr at most stations. Fitted with the two-mode model and GNSS-picked transitions like the other margins, Cascadia gives a median $R^2$ of 0.40 (Table S12).

## Text S4. Data-Only Transition Threshold

For each margin, the median interval between transitions is computed over all stations for threshold fractions $f = 0.15, 0.20, \ldots, 0.60$ (Fig. S1). The plateau fraction is the smallest $f$ with $|M(f+0.05)/M(f)-1| < 0.10$ and $|M(f+0.10)/M(f)-1| < 0.15$, where $M(f)$ is the median interval. Table S5 lists the full curves. The rule uses only the GNSS displacement: no catalog or published recurrence enters the choice of $f$. A plateau means that raising the threshold further no longer removes releases, so the remaining transitions are the large, recurring drops rather than noise. Boso, Cook Inlet, and Oaxaca have no plateau: in Boso the median interval keeps growing with $f$, consistent with a recurrence that changed after 2011, and Cook Inlet and Oaxaca run out of transitions before the curve flattens. In Kapiti/Manawatu the plateau is reached at $f = 0.40$ (median interval 5.44 yr).

In long releases the bent-line regression can place the onset at the bend at the bottom of the drop. Where the onset falls after half of the drop, it is therefore searched again in a window from 120 days before the peak to the half-drop point. This changes no transition in Hikurangi and moves the onsets of 38 other series, most of them in Boso, the Bungo Channel, and Cascadia.

## Text S5. Phase Space Reconstruction

The embedding follows Section 2.4 of the main text; here we give the details of the lag, dimension, and rotation.

*Average Mutual Information (AMI).* To select a time delay $\tau$ that avoids over-correlation between coordinates, we calculate the Average Mutual Information:

$$I(\tau) = \sum_{i,j} P(u(t), u(t+\tau)) \ln \frac{P(u(t), u(t+\tau))}{P(u(t))P(u(t+\tau))} \tag{S5}$$

where $P(u(t))$ and $P(u(t+\tau))$ are the marginal probability distributions of the displacement signal, and $P(u(t), u(t+\tau))$ is the joint probability density. The first local min-

imum defines the lag where the delayed coordinates are maximally independent while remaining part of the same dynamical trajectory (Fraser & Swinney, 1986; Abarbanel et al., 1993).

*False Nearest Neighbors (FNN).* We use the False Nearest Neighbors method to determine the minimum dimension $m$ required to unfold the attractor without self-intersection (Kennel et al., 1992; Abarbanel et al., 1993). The criterion for a false neighbor is defined as:

$$\frac{|u(t+m\tau) - u^{(NN)}(t+m\tau)|}{||\mathbf{Y}_m(t) - \mathbf{Y}_m^{(NN)}(t)||} > R_{tol} \tag{S6}$$

where the numerator represents the distance between a point and its nearest neighbor when projected into the $(m+1)$-th dimension and $R_{tol} = 0.1$ or 10%. The criterion gives $m = 4$ at most stations, as expected for correlated noise, and we use $m = 3$, the number of state variables of the model.

*Principal Component Analysis (PCA) rotation.* To orient the manifold for analysis, we construct a trajectory matrix $\mathbf{X}$ from the reconstructed state vectors:

$$\mathbf{X} = \begin{bmatrix} \mathbf{Y}(t_1) \\ \mathbf{Y}(t_2) \\ \vdots \\ \mathbf{Y}(t_n) \end{bmatrix} \tag{S7}$$

We perform a Singular Value Decomposition (SVD) on this mean-centered matrix to identify the directions of maximum variance (Broomhead & King, 1986; Abarbanel et al., 1993). We then apply the orthogonal transformation $\mathbf{Y}_{rot} = \mathbf{X}\mathbf{V}$, where $\mathbf{V}$ is a rotation matrix whose columns define an orthonormal basis. In this rotated frame, PC1 isolates the secular tectonic drift, while PC2 and PC3 reveal the underlying SSE cycles as distinct, planar oscillations.

For display in Figs. 2 and 3 of the main text, the physics filter is smoothed over 31 days before embedding, which removes day-scale kinks from the interpolated model kernels without changing the shape of the cycle, and delay vectors that span the 2015.7 antenna change at ALBH are left out. In Fig. 3E, a point of the trajectory is drawn red when the displacement within its delay window (200 days at GISB) spans more than 17.5 mm, halfway between the red- and black-mode amplitudes of 25 and 10 mm, and black otherwise.

## Text S6. Overfitting Controls

The main text reports the shared-parameter control. A single vector of the seven model parameters is optimized by Differential Evolution for the whole record of a station, using 5-day subsampling in the optimization and daily data for $R^2$. Within each segment the model restarts at the transition, and one level per segment is fitted by least squares. The GNSS-picked transitions are compared with five random sets per station, and as a baseline we also report the fit of the cycle levels alone, without the physics. Over the 69 series of the eleven margins, the picked transitions give the better fit in 80% of comparisons (median $R^2$ 0.63 against 0.49), and they add 0.17 to the fit of the cycle levels alone, against 0.08 for random transitions (Table S7 and Fig. S14; per-station values in Table S12). At GISB the shared fit reaches $R^2 = 0.82$ at the picked transitions against 0.41 at random ones, and in Kapiti/Manawatu the picked transitions beat all five random sets at every station ($R^2$ 0.53, 0.70, and 0.82 at DNVK, KAPT, and TAKP, against random medians of 0.22, 0.39, and 0.39).

We also ran a segment-wise control, in which each segment keeps its own parameters as in the main fits. For all 69 series, three random sets of transitions with the same number as the picked set, at least 60 days apart and 60 days from the record ends, were

fitted with the same bounds, with three Differential Evolution runs for both real and random sets. The picked transitions give a median $R^2$ of 0.69 against 0.57 and the better fit in 70% of comparisons, led by Kapiti/Manawatu (100%), the Bungo Channel (96%), and Hikurangi (95%; 0.76 against 0.61), then Oaxaca (89%), Boso and Cascadia (71%), Guerrero and Yaeyama (56%), Nicoya (47%), and Cook Inlet and Manta (42%). With separate parameters in every segment, the model is flexible enough that $R^2$ alone separates real from random transitions only where the releases are large and regular, which is why the shared-parameter control is used in the main text.

To test how precisely the fit locks onto the transitions, we repeated the shared-parameter fit with every transition of a station moved by a random amount drawn uniformly within $\pm J$ days ($J = 15, 30, 60, 120, 240$; three draws each), keeping their number and order. Averaged over the three draws, the change in $R^2$ relative to the picked transitions is $-0.001$ at $\pm 15$ and $\pm 30$ days ($p = 0.75$ and 0.57, paired Wilcoxon test over 61 series), $+0.006$ at $\pm 60$ days ($p = 0.05$), $+0.046$ at $\pm 120$ days (picked better in 69% of series, $p < 0.001$), and $+0.072$ at $\pm 240$ days (75%, $p < 0.001$). The loss at $\pm 240$ days is largest in Hikurangi (0.21) and Nicoya (0.10) and close to zero in the Bungo Channel, Cook Inlet, Guerrero, and Oaxaca, which have few, long releases.

## Text S7. Seismicity by Slow Slip Depth

*Method.* Earthquakes are declustered with the Gardner–Knopoff windows (Gardner & Knopoff, 1974), and the magnitude of completeness $M_c$ of each catalog is the maximum-curvature estimate plus 0.2 (Wiemer & Wyss, 2000). A release window runs from the transition onset to the lowest point of the release, with a minimum of 10 days. Each earthquake is assigned to its nearest station, and the rate inside that station's release windows is compared with the rate outside. The null shifts all release windows of a margin together by one random circular lag (1000 lags), which keeps the number, length, and clustering of the windows; we report the rate ratio and its one-sided $p$-value. The two primary tests use near-station brittle earthquakes (shallower than 30 km, within 50 km of a station, at $M_c$ and $M_c{+}0.5$) and, where the slow slip patch is mapped, earthquakes on the patch (in Hikurangi, GeoNet earthquakes within 10 km of the Slab2 interface (Hayes et al., 2018) where the interface is 5–20 km deep; 34.8–35.6°N, 140.2–141.0°E, 10–35 km in Boso). Results are listed by margin in Table S8, by depth in Table S9, and for Boso before and after 2011 in Table S10.

*Hikurangi transitions and earthquakes.* For Table S6, we count the transitions with at least one earthquake within $\pm W$ days and compare the count with the same count after shifting all seven stations' transitions together by a random circular lag (5000 lags). “Shallow” here means shallower than 60 km. Besides the 59 of 72 transitions with a shallow M5+ earthquake within 300 km and 60 days (42 expected), 24 have an M5.5+ earthquake (15.5 expected, $p = 0.03$). M4+ earthquakes are too frequent to test, since almost any date has one within 60 days. Of the nine M5+ earthquakes that produced a displacement jump at GISB (Truttmann et al., 2024), eight fall within 120 days of a transition (3.2 expected, $p = 0.007$); the exception is a deep (186 km) M5.6 in 2023. The other 15 M5+ earthquakes within 300 km, which left no jump, are no closer to the transitions than chance (4 of 15). The 2010 and 2019 Gisborne SSEs are picked as transitions without a jump-producing earthquake, but both coincide with M4.6 earthquakes within 70 km during the release, and an offshore M5.0 preceded the 2010 onset by a week. We do not interpret the alignment as the earthquakes causing the transitions.

*Additional results.* In Hikurangi, the near-station test uses 377 earthquakes at $M \geq 3.3$, and the increase is concentrated at 0–15 km (1.60, $p = 0.010$). On the slow slip patch, earthquakes are 1.24 times more frequent at $M \geq 3$ ($p = 0.013$, 499 earthquakes) and 1.15–1.17 at $M \geq 3.5$ to 4.5 ($p \geq 0.2$). In Boso, the on-patch increase is 1.19–1.60 across thresholds ($p = 0.03$–$0.21$). It comes from the years before 2011 at $M \geq 1.5$ (1.32 against 1.02 after) and is larger after 2011 at $M \geq 2.5$ (1.61), when the Boso recurrence short-

ened. In Manta, the 24 near-station earthquakes at $M \geq 4.2$ are 1.7 times more frequent during releases ($p = 0.07$). Yaeyama gives a ratio of 0.98 over 3671 earthquakes. Kapiti/Manawatu gives 0.88 at $M \geq 3.3$ (267 earthquakes) and 0.76 at $M \geq 3.8$, with no significant depth bin. In the Bungo Channel, brittle earthquakes rise at most weakly (1.23 at $M \geq 0.8$, $p = 0.04$; 1.13 at $M \geq 1.3$), against 1.7–1.9 for low-frequency events. In Cascadia, PNSN tremor (Wech, 2010) rises during every release at all eight stations (1.7–3.8; Fig. S13). The modal weight $\phi$ at the time of each earthquake is distributed as at random times in eight margins, and in Cascadia, Cook Inlet, and Boso earthquakes fall slightly later in the cycle (mean rank 0.53, 0.54, and 0.52, $p \leq 0.04$), consistent with their slightly lower rate during releases, so the seismic signal comes from the transitions rather than from the position within the cycle.

## Text S8. Forecasting

Forecasts use a local linear approximation of the phase space flow (Fan et al., 2021). For the current state $\mathbf{Y}_{\text{now}}$, the $k$ nearest historical states $\mathbf{Y}_j$ and their successors $\mathbf{Y}_{j,\text{next}}$ define a local affine map $\mathbf{M}$, estimated by ridge regression,

$$\min_{\mathbf{M}} \left( \sum_{j=1}^{k} w_j \left\| \mathbf{Y}_{j,\text{next}} - \mathbf{M} \begin{bmatrix} \mathbf{Y}_j \\ 1 \end{bmatrix} \right\|^2 + \lambda \|\mathbf{M}\|_F^2 \right), \qquad w_j = \left( 1 - \left( \frac{d_j}{d_{max}} \right)^3 \right)^3, \tag{S8}$$

where $\|\mathbf{M}\|_F$ is the Frobenius norm, $\lambda = 0.1$ prevents singular matrices, $d_j$ is the distance to the $j$-th neighbor, and $d_{max} = 1.01 \max(d_j)$. The forecast applies $\mathbf{M}$ step by step. The number of neighbors ($k$ between 60 and 200) is chosen per station on a 10-day validation window before the start.

*Forecast design.* Forecasts are issued every 10 days from 100 days before each of the two most recent transitions at a station up to the transition, and extend one year. At every start, the open segment is refitted with fifteen runs using only data before the start, and closed segments keep their ensemble fit. The same forecast is applied to the raw residuals and to a Savitzky-Golay filter (31-day window, third order), and the trend of the last 90 days is extrapolated as a further baseline.

*Quality norms.* The RMSE of a forecast can be split into a level offset, an amplitude mismatch, and a timing term $2\sigma_f \sigma_o (1 - r)$, with $\sigma_f$ and $\sigma_o$ the standard deviations of the forecast and observed displacement and $r$ their correlation. Over the following year $r$ is close to zero for all three inputs (median 0.02, $-0.02$, and 0.06 for the physics filter, Savitzky-Golay filter, and raw data), so the timing term grows with the amplitude of the forecast, and the raw-data forecasts, which move by a median 0.12 of the observed range, have the lowest RMSE. Scoring against a 61- or 121-day running mean of the data, or against the physics fit, gives the same result. We therefore score the cycle with four norms (Table S13). Amplitude is the range of the one-year forecast divided by the observed range. Recurrence is twice the lag of the first minimum of the autocorrelation of the detrended forecast, compared with the median interval between earlier transitions at the station, for the 32 series whose recurrence is shorter than 700 days. Release detected is whether the largest 60-day drop of the forecast reaches half the observed release, and release timing whether that drop also falls within 90 days of the transition. Per series, the amplitude, recurrence, and RMSE are the median over its forecasts and the release norms the share of its forecasts, and series are compared with a paired Wilcoxon test. Cascadia, fitted with a single mode in the main text, is left out. Physics-filter forecasts are closer than Savitzky-Golay forecasts on amplitude, recurrence, release detection, and release timing, and the advantage in release timing is largest for forecasts issued 50–90 days before the transition. Higher $R^2$ goes with a larger signal relative to the day-to-day noise ($\rho = 0.91$ between $R^2$ and the ratio of the 5–95% range to the day-to-day scatter, 61 series). The number of cycles in the record improves release detection ($\rho = 0.61$, $p < 0.001$).

*RMSE-based skill.* As a standard check, each forecast is also ranked by its RMSE against the observed change after the start (over 90, 180, and 365 days) among the RMSEs between the same forecast and the observed change after 300 random dates at the same station, at least six months from the start (Table S11). A forecast without information ranks at the 50th percentile, and intervals are from 3000 bootstrap resamples of stations. In Hikurangi, the physics-filter forecasts rank at the 42nd percentile (95% interval 33–51), against the 64th for the raw data and the 78th for the trend, and the Savitzky-Golay forecasts rank similarly (38th) but recover less of each release (68% of the observed, against 86%). Outside Hikurangi, all inputs rank close to chance (56th–59th percentile), although individual forecasts follow the following year closely, for example at HUA2 (2025), I041 (2002), and TAKP (2014). In Cascadia and Yaeyama, where slow slip is small and regular, even the flat raw-data forecasts rank well (30th and 44th). At horizons of 14 to 90 days no input ranks better than random futures. As RMSE favors forecasts that barely move (see above), this ranking measures the timing of the cycle more than its shape. The drops in the forecasts fall a median 69 days from the true Hikurangi transitions (154 forecasts of 14 transitions), but no closer than with the predicted lead times shuffled among forecasts (63 days), so the forecasts anticipate a release at the typical spacing of the cycle rather than at the date of each transition.

*What controls forecast quality.* Over the 63 series with forecasts, the RMSE-based percentile does not depend on the record length ($\rho = 0.08$, $p = 0.55$) or on the distance from the station to the trench, taken as the nearest subduction boundary of Bird (2003) (55 to 320 km, $\rho = 0.05$), and noisier series rank slightly lower ($\rho = 0.25$, $p = 0.04$). Series with more segments rank lower for every input ($\rho = -0.49$ for the physics filter and $-0.54$ for the raw data), as the frequent small cycles of Cascadia and Yaeyama are easy to match with any forecast, and the gain of the physics filter over the raw data does not depend on any of these factors ($|\rho| \leq 0.18$). The quality norms, in contrast, improve with the number of cycles in the record (see above).

## Text S9. Software and Website

The code for this study (data download, cleaning, transition detection, physics fits, forecasts, and every test in this Supporting Information) is archived on Zenodo (Keane et al., 2026b) and available at `https://github.com/vkeane29/slow-slip-physics-filter`, where the README lists the script behind each table. The cleaned GNSS series, fits, and forecasts are archived on Zenodo (Keane et al., 2026a), and the Slow Slip Atlas website (`https://vkeane29.github.io/Slow-Slip-Atlas/`) shows the fits, phase spaces, and forecasts for every tested location (Keane et al., 2026c).

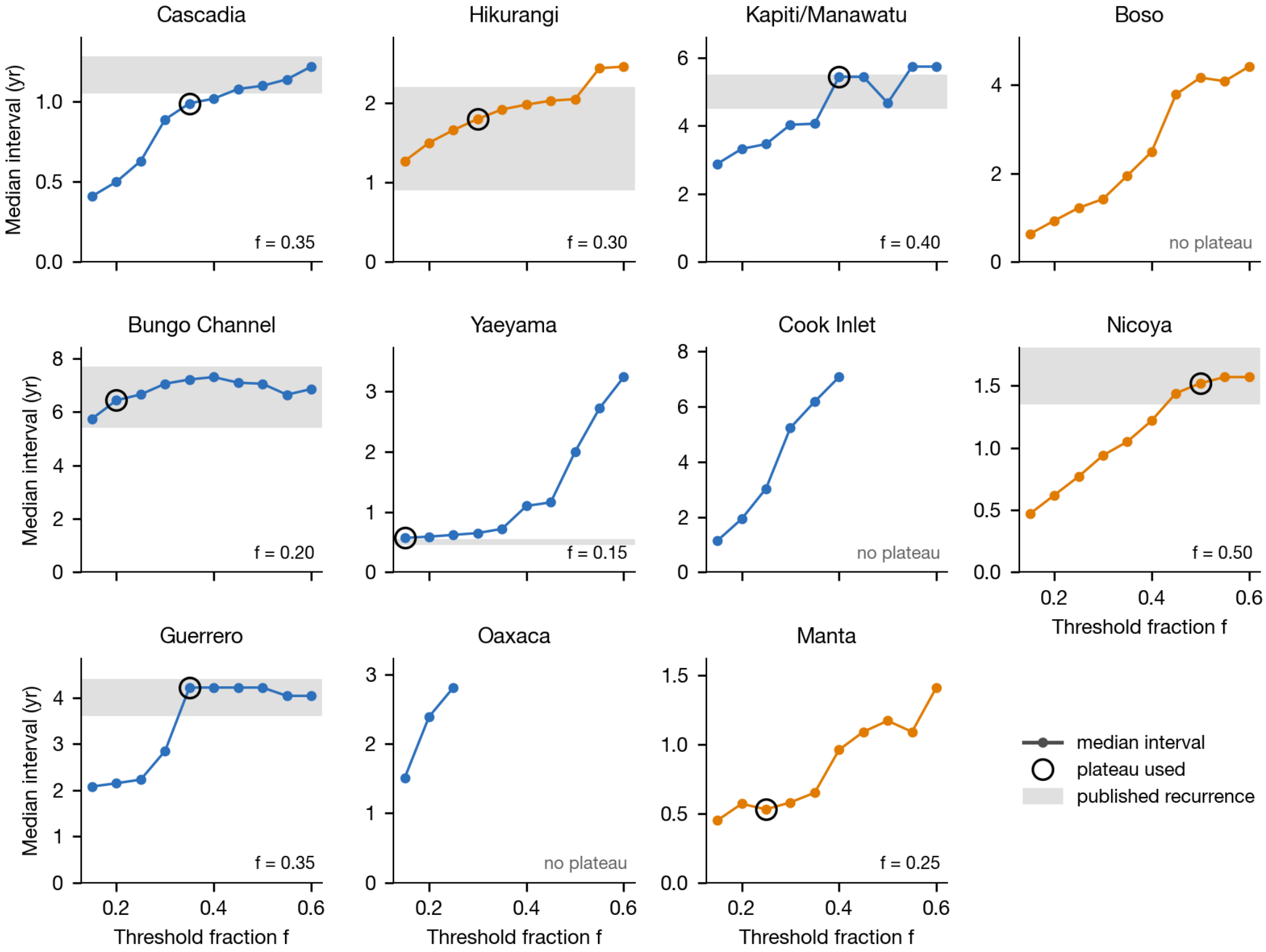


**Figure S1. Median transition interval against threshold fraction.** For each margin, the median interval between GNSS-picked transitions over all its stations as the threshold fraction $f$ increases from 0.15 to 0.60 in steps of 0.05 (Text S4, Table S5). Orange curves are shallow and blue curves deep margins. The gray band shows the published recurrence (Table 1 of the main text) widened by 10%, and the black circle marks the plateau fraction used in the fits, the smallest $f$ beyond which the median interval changes by less than 10% over one step and less than 15% over two. Boso, Cook Inlet, and Oaxaca have no plateau and are fitted at $f = 0.20$. The choice of $f$ uses only the GNSS displacement.

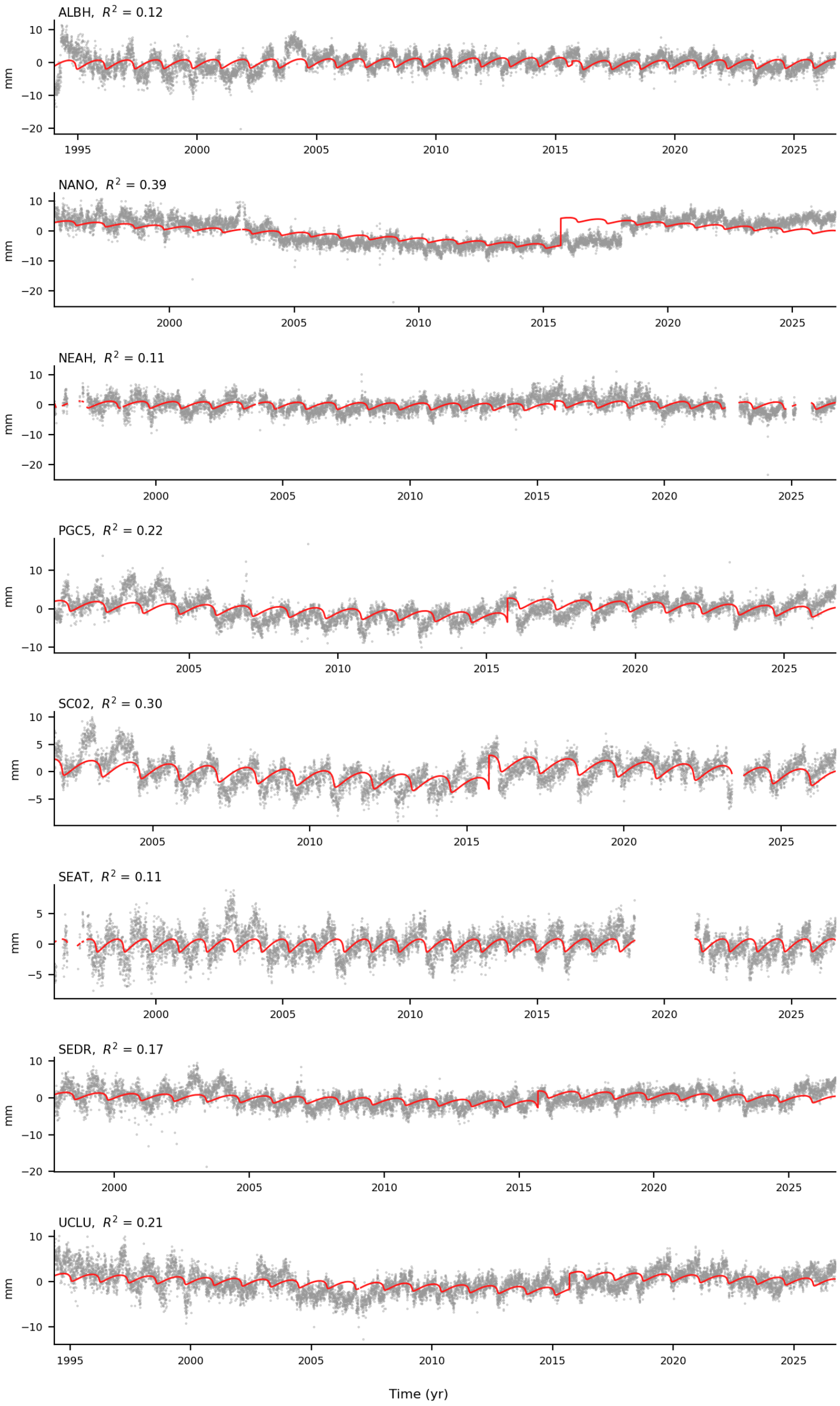


**Figure S2. Single-mode fits at every Cascadia station.** Detrended, deseasoned displacement (gray points) at the eight Cascadia stations and the single-mode fit used in the main text (red). The fit scales the periodic kernel of the ALBH solution of Poulet et al. (2014) with a free amplitude, period, phase, trend, and offset, and allows one step in phase and level at the 2015.7 antenna change (Text S3). At most stations it recovers a cycle of about 1.2 yr. The $R^2$ of each station is given above its panel and in Table S12.

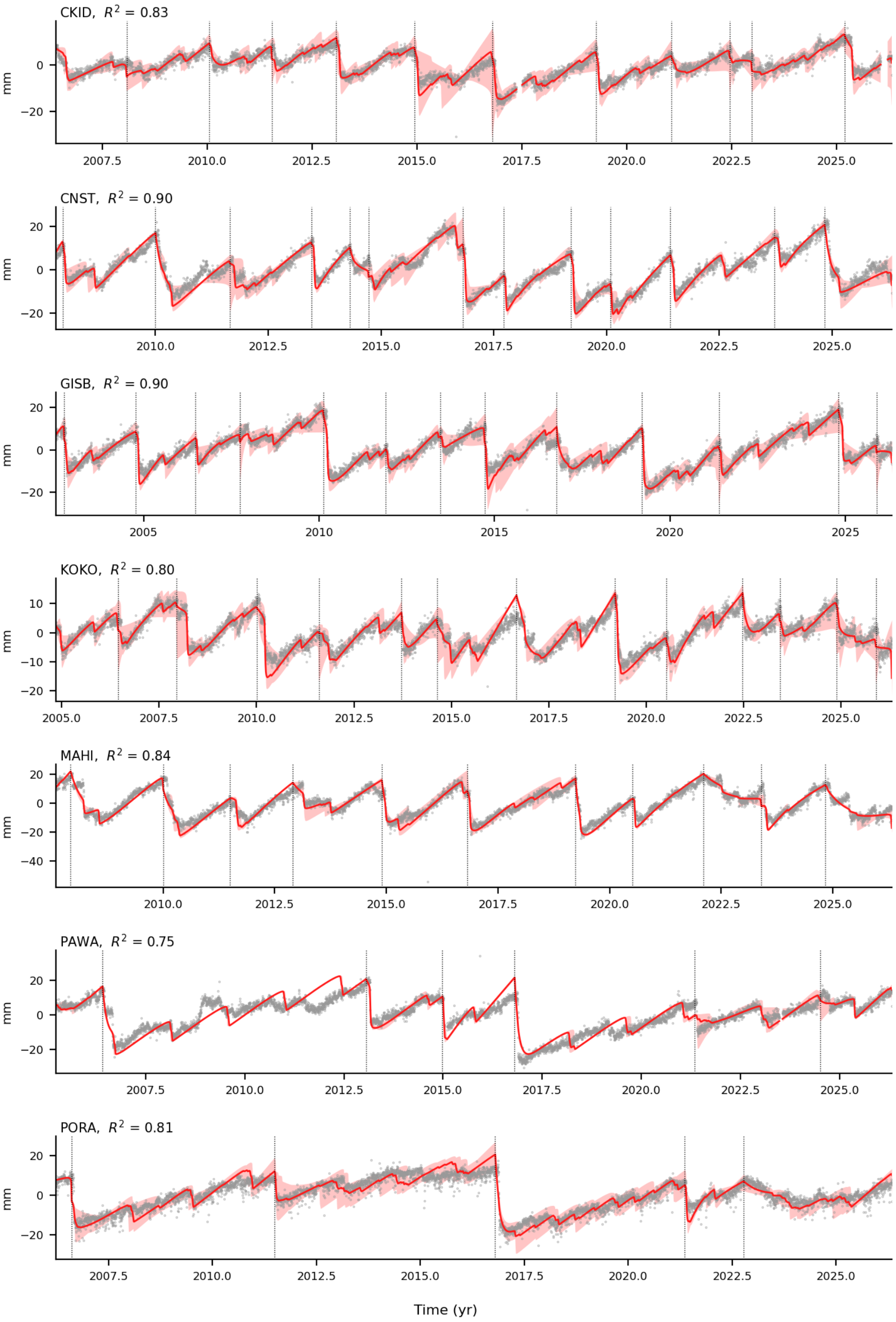


**Figure S3. Two-mode fits at every Hikurangi station.** Detrended, deseasoned displacement (gray points), the mean of the fifteen Differential Evolution runs of the two-mode model (red), and the range of the fifteen runs (shaded) at the seven Hikurangi stations. Dotted lines mark the GNSS-picked transitions, picked from the displacement alone at the plateau fraction $f = 0.30$ (Text S4). At each transition the modal weight $\phi$ resets and a new segment with its own seven parameters begins (Table S4). The $R^2$ of each station is given above its panel and in Table S12.

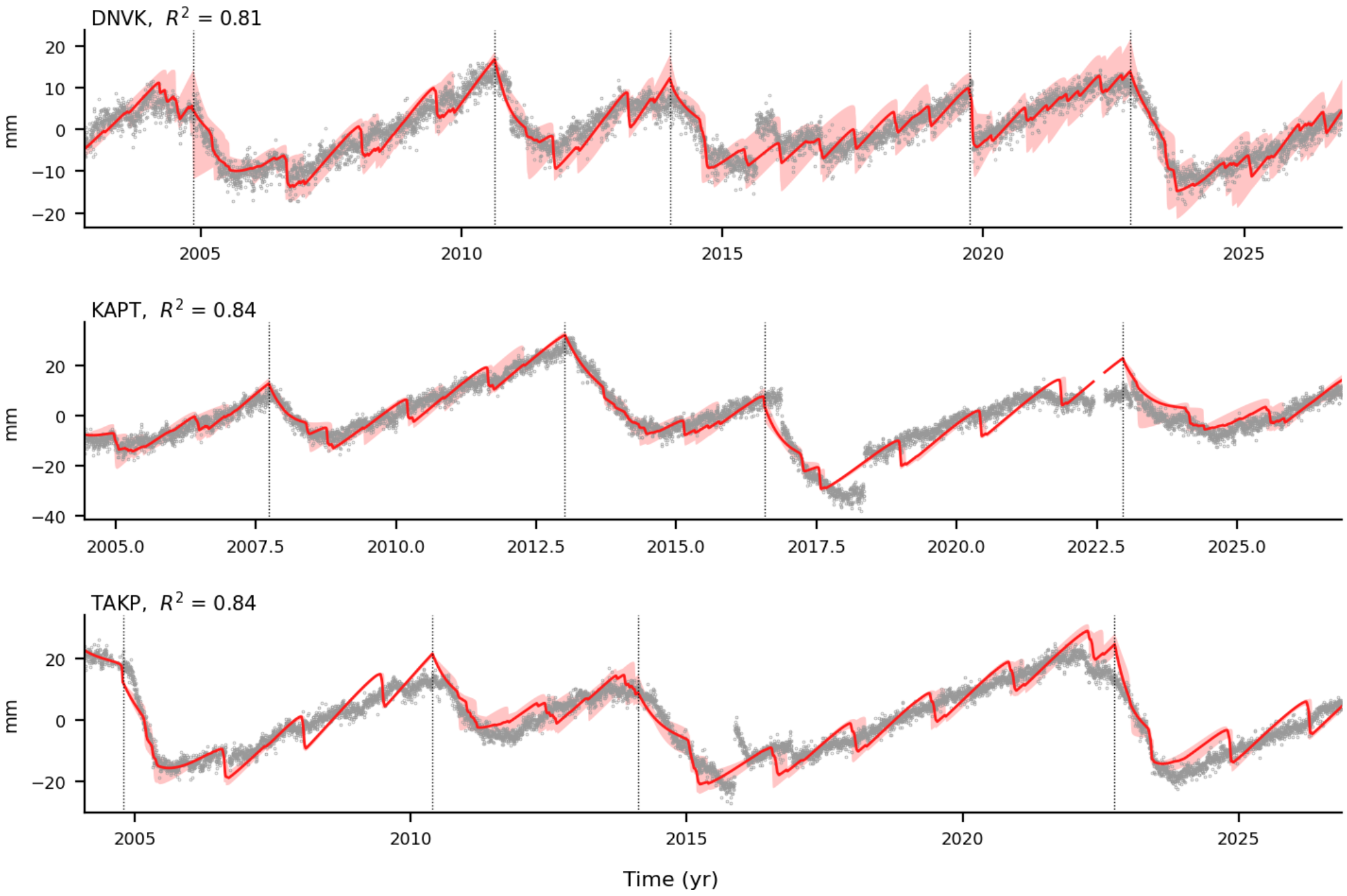


**Figure S4. As Fig. S3, Kapiti/Manawatu.** Two-mode fits at DNVK, KAPT, and TAKP at the plateau fraction $f = 0.40$, with four to five transitions per station about five years apart. Offsets at the 2016 Kaikōura earthquake and at equipment changes are removed before fitting (Text S2).

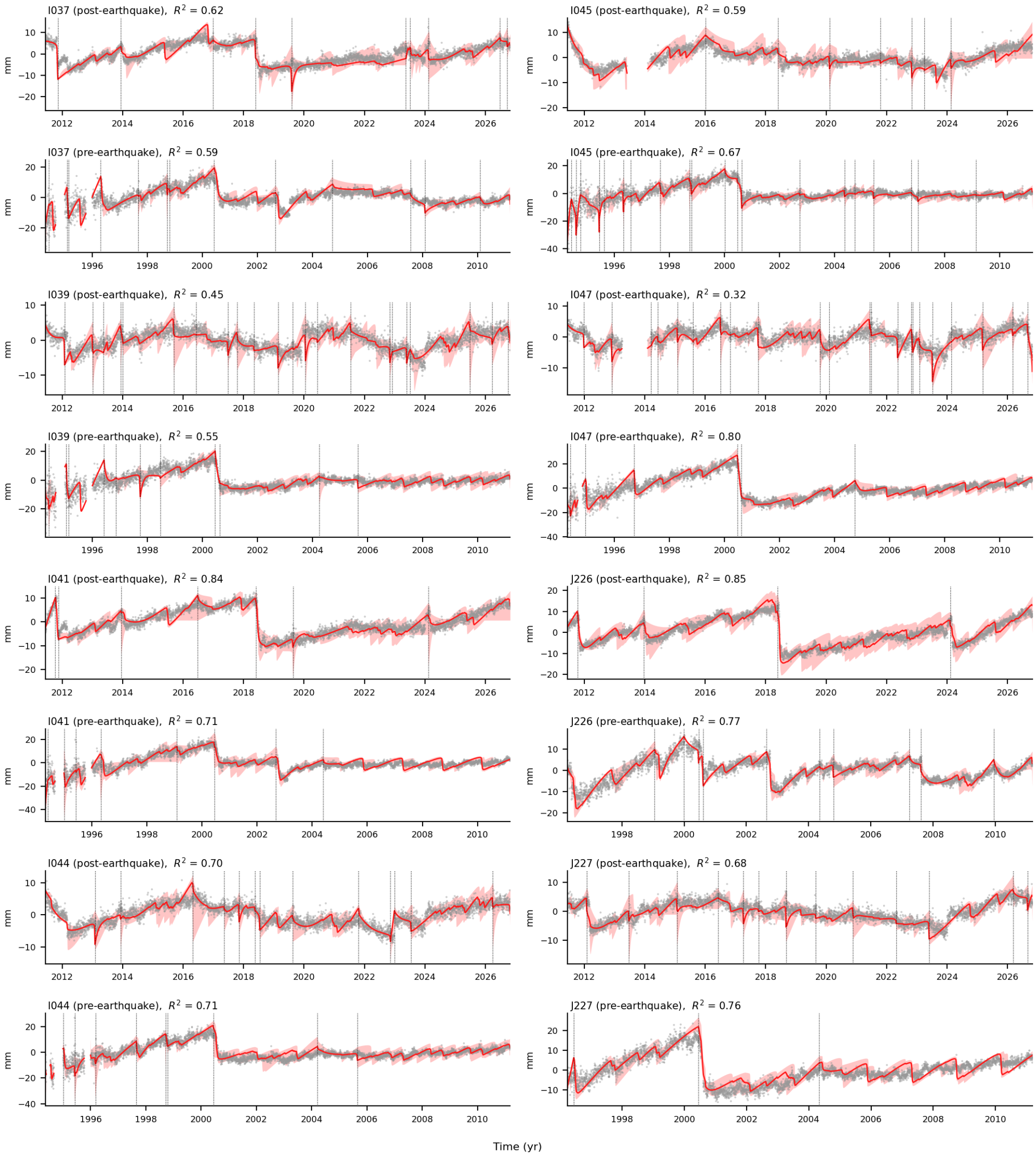


**Figure S5. As Fig. S3, Boso.** Two-mode fits at the eight Boso stations. Each record is split at the 2011 Tohoku earthquake into a pre and a post series (sixteen series), fitted separately, with an afterslip term in the post series (Text S2). Boso has no plateau, so transitions are picked at $f = 0.20$.

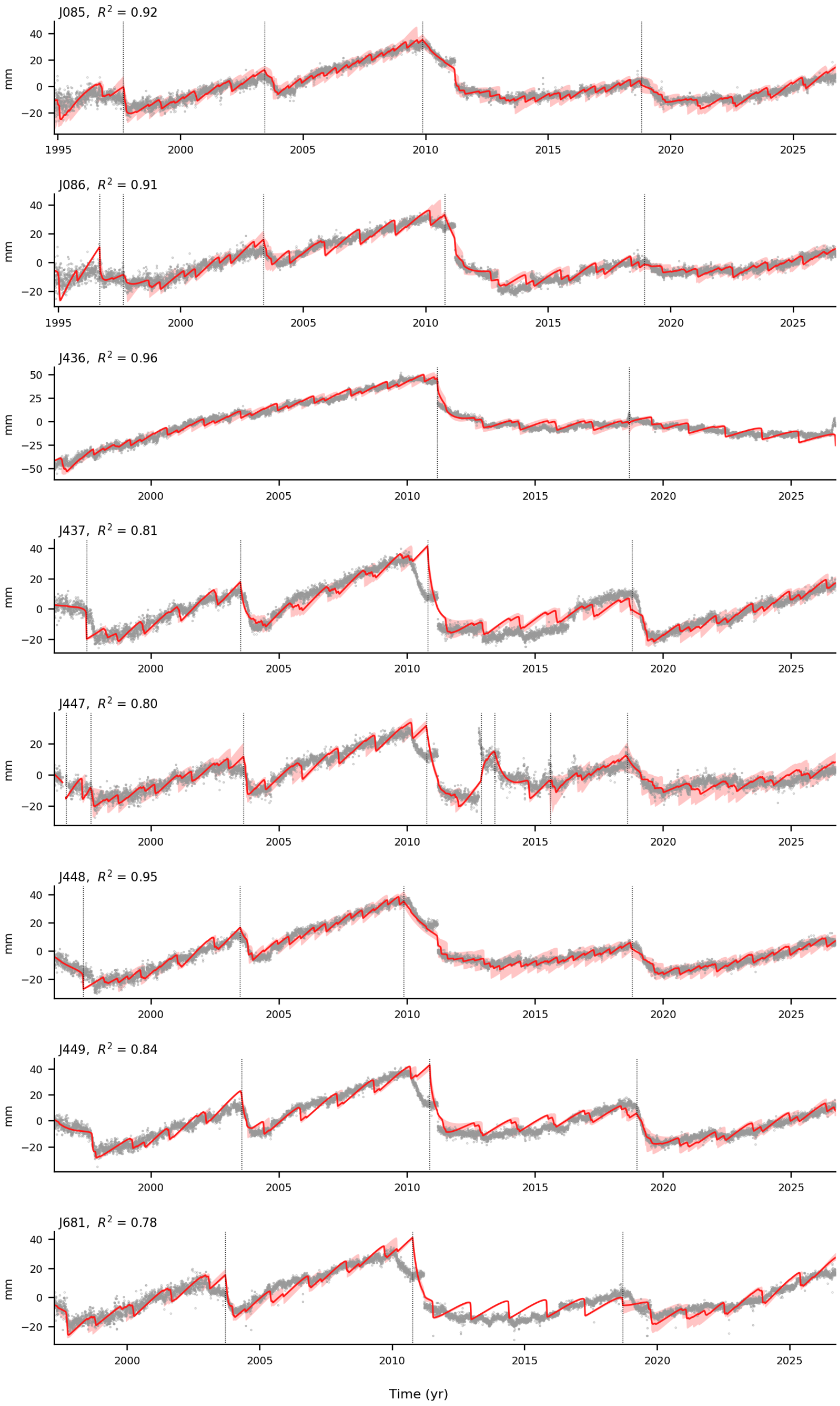


**Figure S6. As Fig. S3, Bungo Channel.** Two-mode fits at the eight Bungo Channel stations at the plateau fraction $f = 0.20$. The long-term slow slip events of the Bungo Channel recur about every six to seven years, so each record holds two to eight transitions.

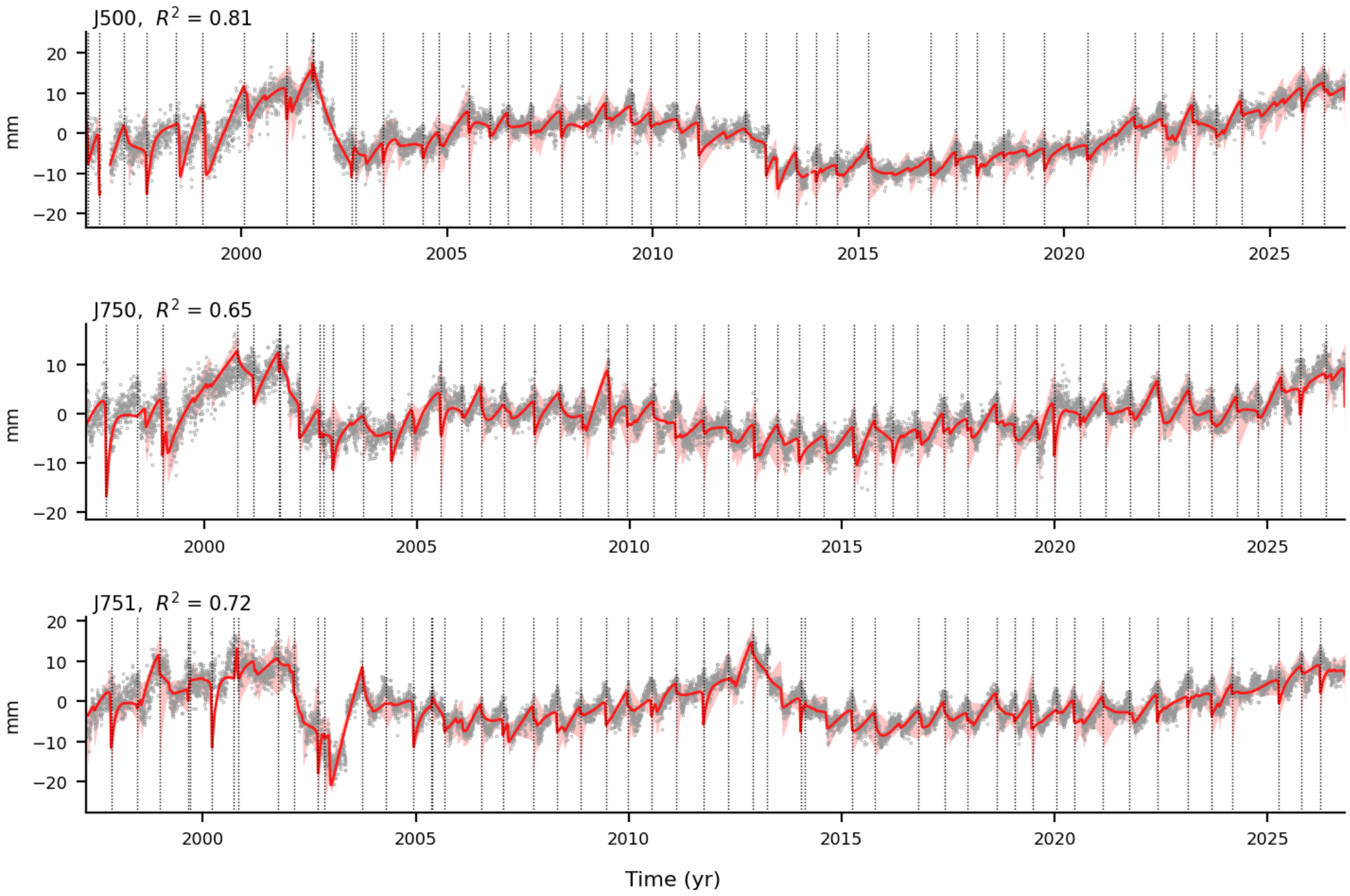


**Figure S7. As Fig. S3, Yaeyama.** Two-mode fits at J500, J750, and J751S at the plateau fraction $f = 0.15$. The small slow slip events of Yaeyama recur about every half year, giving 45 to 52 transitions per station.

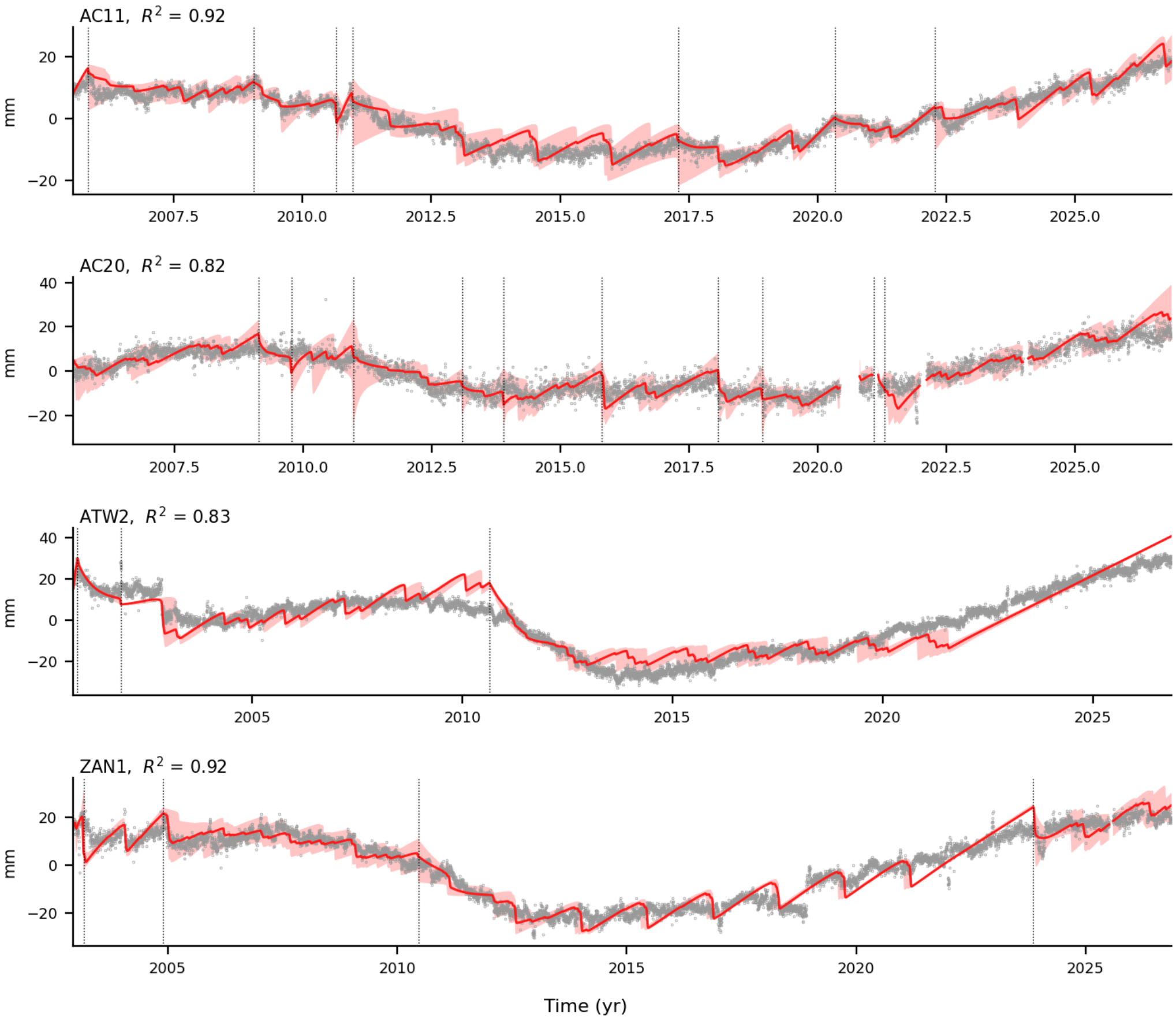


**Figure S8. As Fig. S3, Cook Inlet.** Two-mode fits at AC11, AC20, ATW2, and ZAN1. Cook Inlet has no plateau, so transitions are picked at $f = 0.20$.

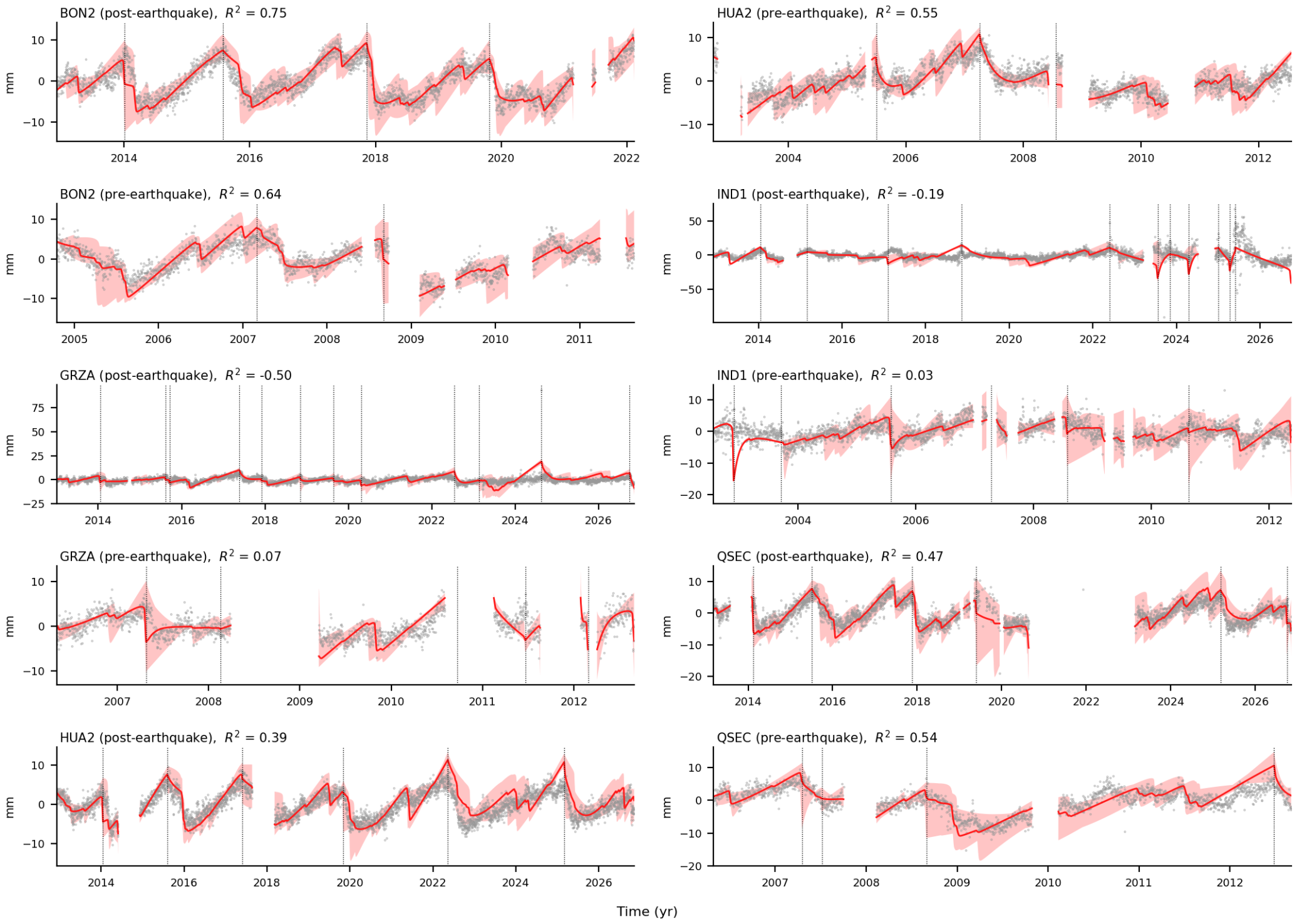


**Figure S9. As Fig. S3, Nicoya.** Two-mode fits at the five Nicoya stations at the plateau fraction $f = 0.50$. Each record is split at the 2012 M7.6 Nicoya earthquake into a pre and a post series (ten series), fitted separately, with an afterslip term in the post series (Text S2).

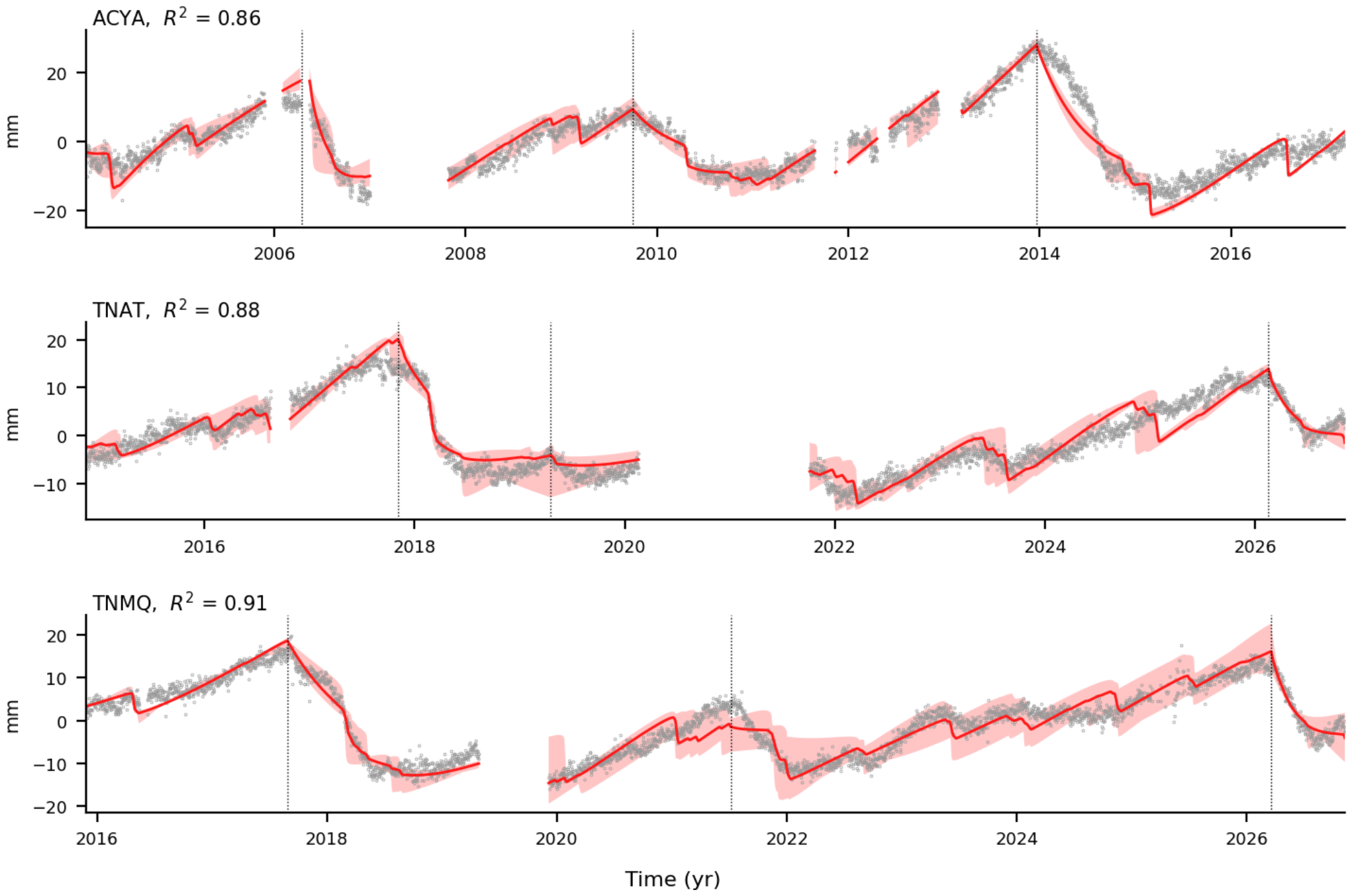


**Figure S10. As Fig. S3, Guerrero.** Two-mode fits at ACYA, TNAT, and TNMQ at the plateau fraction $f = 0.35$. Station ZIHU is left out, as its record has a gap from 2004 to 2013 and holds the unmodeled postseismic motion of the 2014 M7.3 Papanoa earthquake.

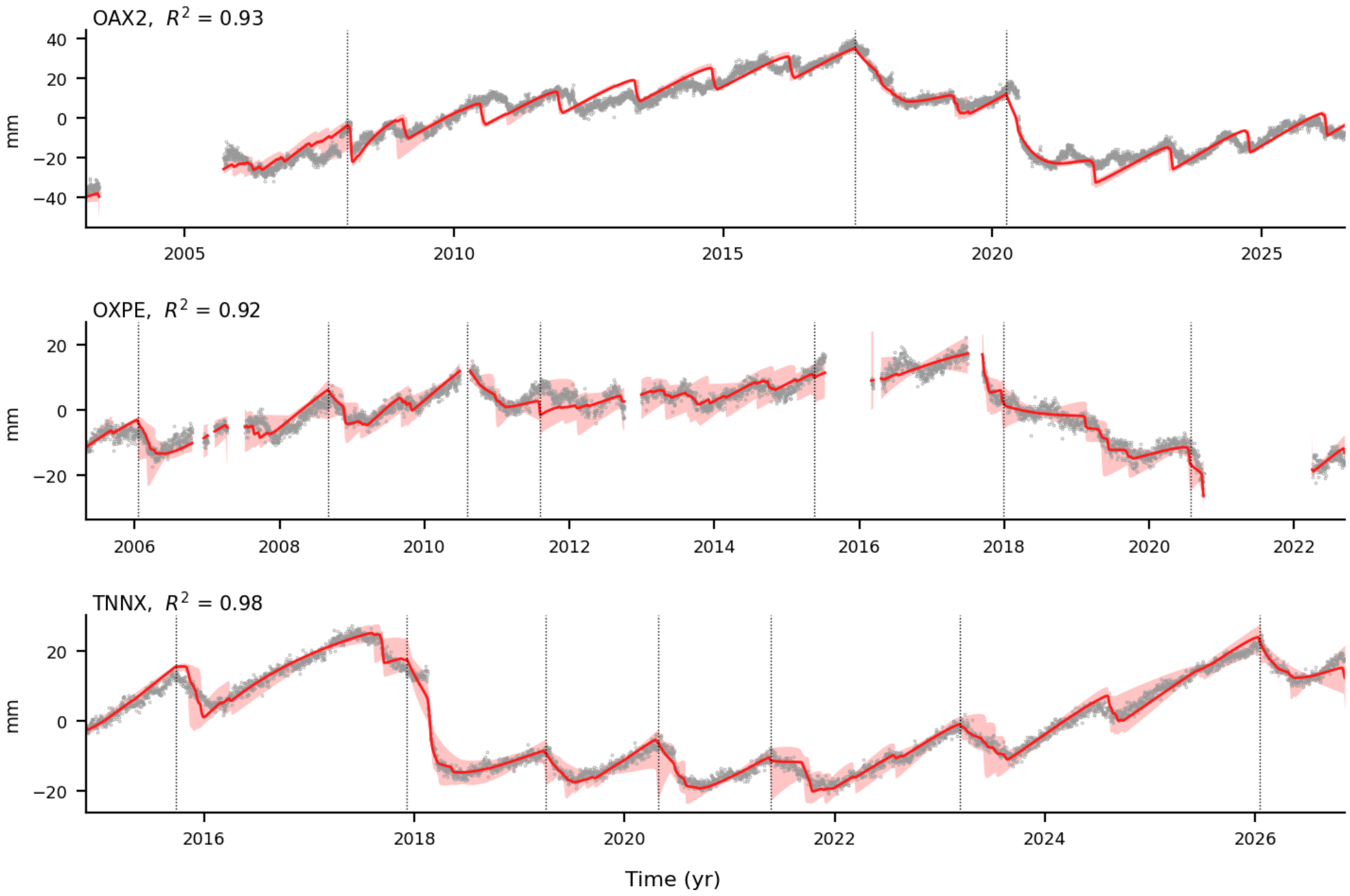


**Figure S11. As Fig. S3, Oaxaca.** Two-mode fits at OAX2, OXPE, and TNNX. Oaxaca has no plateau, so transitions are picked at $f = 0.20$.

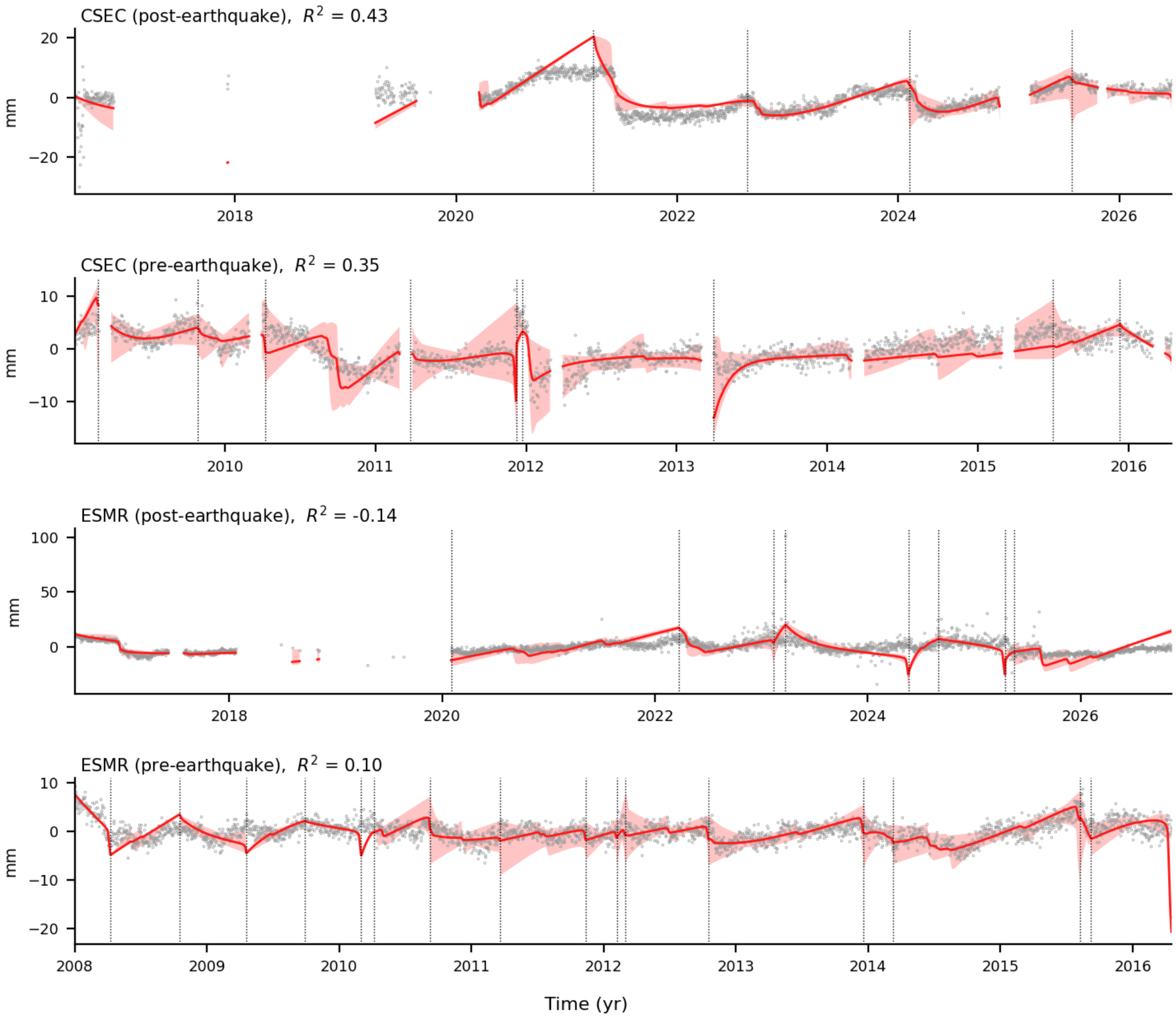


**Figure S12. As Fig. S3, Manta, Ecuador.** Two-mode fits at CSEC and ESMR at the plateau fraction $f = 0.25$. Each record is split at the 2016 M7.8 Pedernales earthquake into a pre and a post series (four series), fitted separately, with an afterslip term in the post series (Text S2).

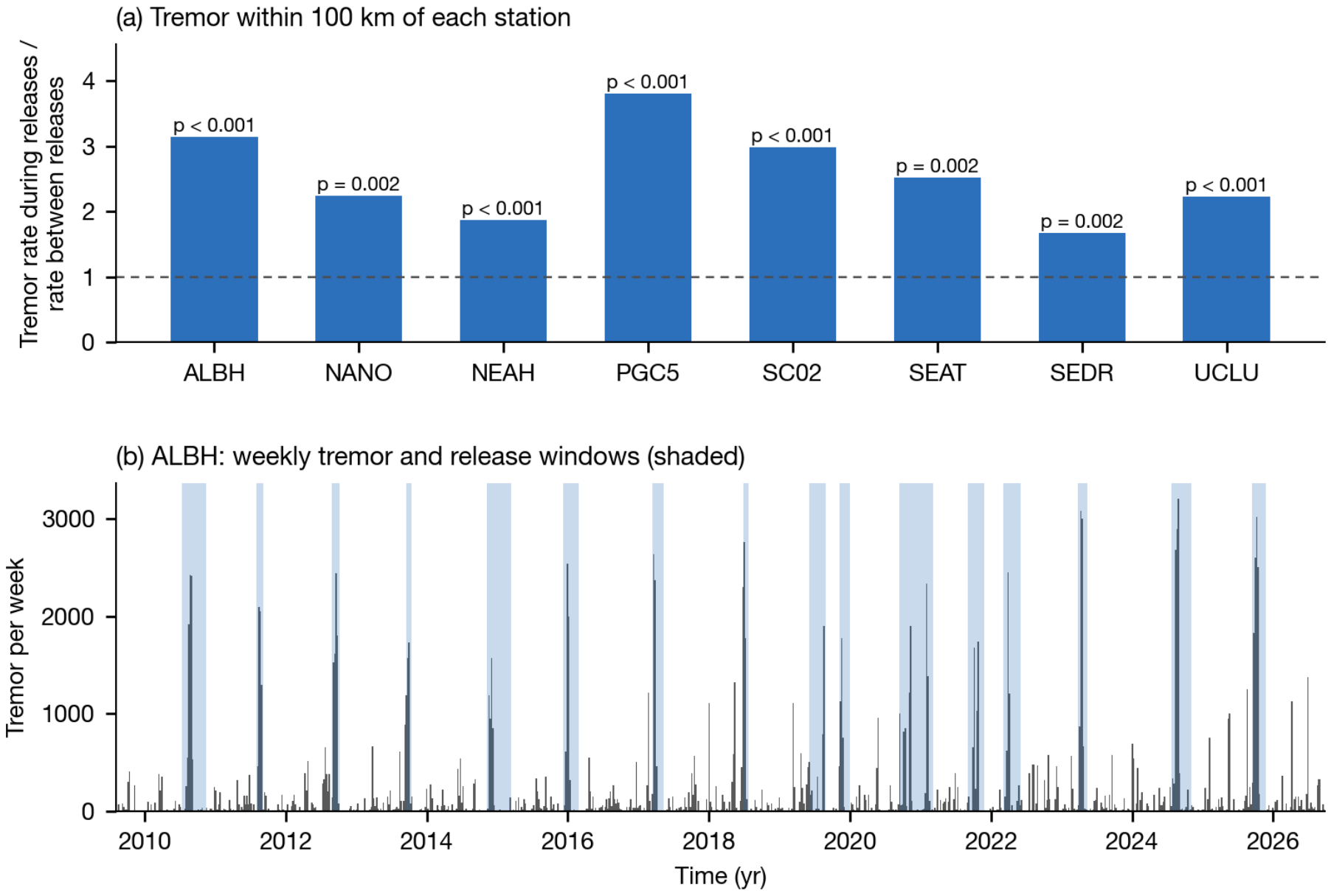


**Figure S13. Cascadia tremor during releases.** (a) Ratio of the tremor rate inside the GNSS-picked release windows to the rate outside them at the eight Cascadia stations, counting PNSN tremor (Wech, 2010) within 100 km of each station, with the one-sided $p$-value above each bar (Text S7). The dashed line marks no change. (b) Weekly tremor count within 100 km of ALBH (gray bars), with the release windows at ALBH shaded. Tremor rises during the releases at all eight stations (1.7 to 3.8 times), whereas brittle earthquakes in Cascadia do not (Table S8).

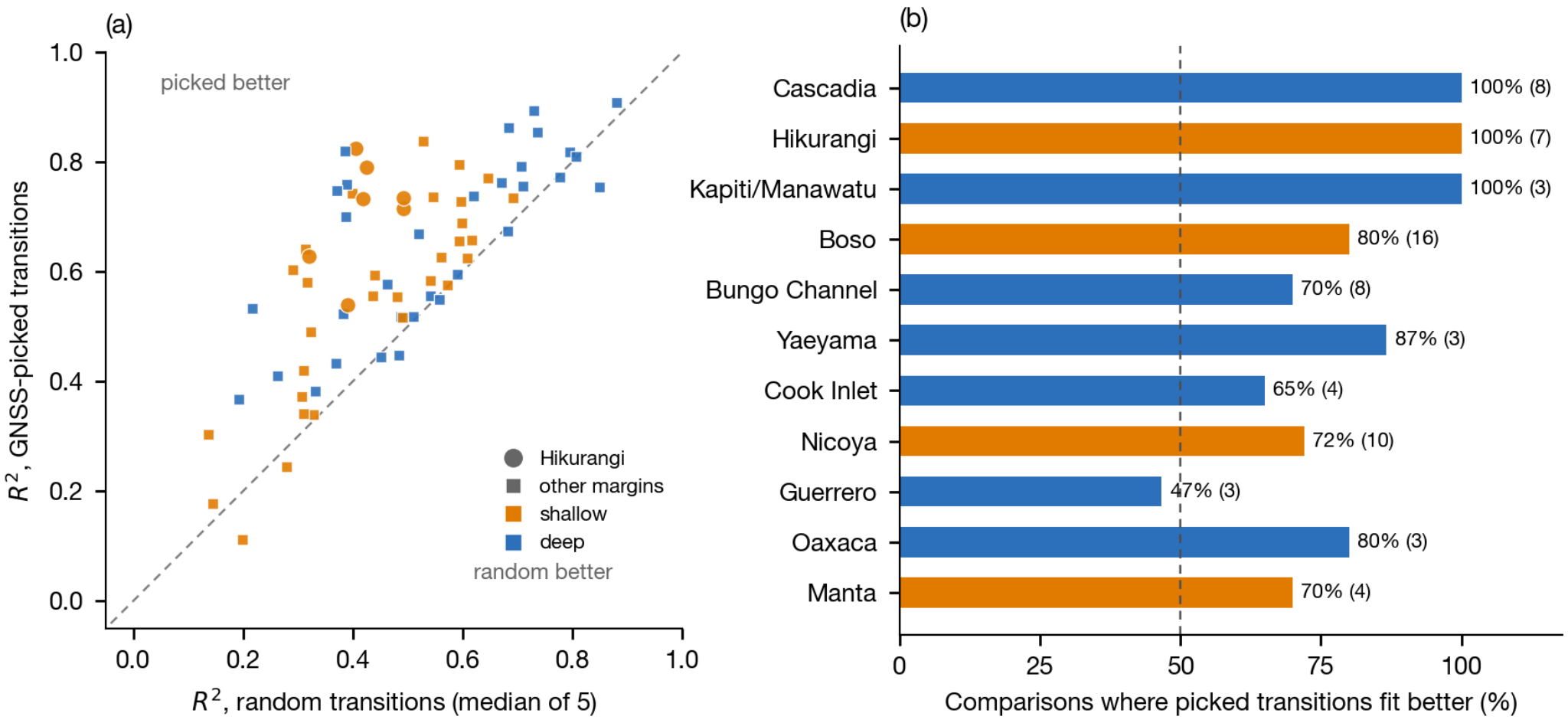


**Figure S14. One cycle shape per station.** (a) $R^2$ of the two-mode model with a single set of seven physics parameters per station, shared by every cycle, at the GNSS-picked transitions against the median over five sets of the same number of random transitions, for 69 series in the eleven margins (orange: shallow, blue: deep margins; circles: Hikurangi, squares: other margins). Points above the dashed line fit better at the picked transitions. (b) Share of comparisons in which the picked transitions fit better, by margin, with the number of series in parentheses; the dashed line marks 50% (Text S6, Table S7).

**Table S1. Limit cycles against $Gr$ at two Lewis numbers.** Recurrence period and displacement step per cycle of the solutions of Eqs. 1–2 of the main text at $Le = 5$ and 7, with all other parameters at the values of Poulet et al. (2014) (Text S1). Below $Gr \approx 8 \times 10^{-7}$ the interface creeps steadily without a limit cycle (–), and above it both the period and the step decrease with $Gr$. The red and black modes used in the fits correspond to $Gr = 1.1 \times 10^{-6}$ and $2.5 \times 10^{-6}$.

| | $Le = 5$ | | $Le = 7$ | |
|---|---|---|---|---|
| $Gr$ | Period (yr) | Step (mm) | Period (yr) | Step (mm) |
| $6.0 \times 10^{-7}$ | – | – | – | – |
| $7.6 \times 10^{-7}$ | – | – | – | – |
| $9.5 \times 10^{-7}$ | 2.47 | 35.1 | 3.16 | 35.4 |
| $1.2 \times 10^{-6}$ | 1.86 | 28.0 | 2.40 | 28.1 |
| $1.5 \times 10^{-6}$ | 1.52 | 22.3 | 1.98 | 22.4 |
| $1.9 \times 10^{-6}$ | 1.29 | 17.7 | 1.69 | 17.7 |
| $2.4 \times 10^{-6}$ | 1.12 | 13.8 | 1.47 | 13.8 |
| $3.0 \times 10^{-6}$ | 0.97 | 10.7 | 1.30 | 10.8 |
| $3.8 \times 10^{-6}$ | 0.85 | 8.5 | 1.16 | 8.7 |
| $4.8 \times 10^{-6}$ | 0.74 | 6.5 | 1.03 | 6.6 |
| $6.0 \times 10^{-6}$ | 0.63 | 4.8 | 0.91 | 5.0 |

**Table S2. GNSS stations.** Stations used in each margin, the span of their records, and the earthquake at which records are split into pre and post series that are fitted separately. Daily positions are from GeoNet for Hikurangi and from the Nevada Geodetic Laboratory for all other stations (Text S2). Guerrero station ZIHU is left out (Fig. S10). Exact station locations are shown on the Slow Slip Atlas website (Text S9).

| Margin | Stations | Years | Split |
|---|---|---|---|
| Cascadia | ALBH, NANO, NEAH, PGC5, SC02, SEAT, SEDR, UCLU | 1994–2026 | – |
| Hikurangi | CKID, CNST, GISB, KOKO, MAHI, PAWA, PORA | 2002–2026 | – |
| Kapiti/Manawatu | DNVK, KAPT, TAKP | 2002–2026 | – |
| Boso | I037, I039, I041, I044, I045, I047, J226, J227 | 1994–2026 | 2011 Tohoku M9.0 |
| Bungo Channel | J085, J086, J436, J437, J447, J448, J449, J681 | 1994–2026 | – |
| Yaeyama | J500, J750, J751S | 1996–2026 | – |
| Cook Inlet | AC11, AC20, ATW2, ZAN1 | 2000–2026 | – |
| Nicoya | BON2, GRZA, HUA2, IND1, QSEC | 2002–2026 | 2012 Nicoya M7.6 |
| Guerrero | ACYA, TNAT, TNMQ | 2004–2026 | – |
| Oaxaca | OAX2, OXPE, TNNX | 2003–2026 | – |
| Manta (Ecuador) | CSEC, ESMR | 2008–2026 | 2016 Pedernales M7.8 |

**Table S3. Noise statistics.** For each margin, the number of series, the median record length, the median RMS of the cleaned displacement and of the residual from the two-mode fit, and the minimum, median, and maximum spectral index $\kappa$ from a Lomb-Scargle periodogram (Text S2). Values of $\kappa$ between 0.4 and 1.1 show correlated noise at every margin. The residual RMS is 1.3 to 5 times smaller than the RMS of the displacement.

| Margin | Series | Years | RMS (mm) | Residual RMS (mm) | $\kappa$ min | $\kappa$ median | $\kappa$ max |
|---|---|---|---|---|---|---|---|
| Cascadia | 8 | 30.7 | 2.5 | 2.0 | 0.73 | 0.76 | 0.94 |
| Hikurangi | 7 | 20.1 | 7.8 | 2.7 | 0.78 | 0.86 | 0.96 |
| Kapiti/Manawatu | 3 | 22.8 | 10.8 | 4.3 | 0.62 | 0.81 | 0.86 |
| Boso | 16 | 15.4 | 5.3 | 2.6 | 0.57 | 0.72 | 0.96 |
| Bungo Channel | 8 | 30.5 | 13.0 | 4.3 | 0.60 | 0.70 | 0.85 |
| Yaeyama | 3 | 29.6 | 5.4 | 2.7 | 0.77 | 0.78 | 0.87 |
| Cook Inlet | 4 | 22.6 | 11.6 | 3.9 | 0.82 | 0.92 | 0.94 |
| Nicoya | 10 | 9.8 | 3.4 | 2.5 | 0.43 | 0.64 | 0.73 |
| Guerrero | 3 | 12.0 | 8.1 | 2.6 | 0.83 | 0.94 | 1.00 |
| Oaxaca | 3 | 17.4 | 13.0 | 2.4 | 0.98 | 1.06 | 1.09 |
| Manta | 4 | 9.1 | 4.0 | 3.1 | 0.50 | 0.76 | 0.87 |

**Table S4. Parameters of each segment and their bounds.** The seven parameters fitted in every segment between two transitions, with fifteen Differential Evolution runs per segment, each with a different random seed (Text S3). The same bounds are used in every margin. Within a segment $\phi$ relaxes from $\phi_{\text{init}}$ toward 1, moving the displacement from the red toward the black mode with relaxation time $\tau$.

| Parameter | Meaning | Bounds |
|---|---|---|
| $\tau$ | relaxation time of $\phi$ | 0.1–3.0 yr |
| $h_{\text{red}}$, $h_{\text{black}}$ | time shift of the red and black kernels | $-5$ to 5 yr |
| $c_{\text{red}}$, $c_{\text{black}}$ | displacement offset of the red and black kernels | $-8$ to 8 mm |
| $v$ | loading rate | 0–30 mm/yr |
| $\phi_{\text{init}}$ | modal weight at the start of the segment | 0–0.25 |

**Table S5. Median transition interval (yr) against threshold fraction $f$.** Median interval between GNSS-picked transitions over all stations of each margin, for $f$ from 0.15 to 0.60 (Fig. S1, Text S4). Bold marks the plateau fraction used in the fits. Boso, Cook Inlet, and Oaxaca have no plateau and are fitted at $f = 0.20$, and – marks fractions at which too few transitions remain to give an interval.

| Margin | 0.15 | 0.20 | 0.25 | 0.30 | 0.35 | 0.40 | 0.45 | 0.50 | 0.55 | 0.60 |
|---|---|---|---|---|---|---|---|---|---|---|
| Cascadia | 0.41 | 0.50 | 0.63 | 0.89 | **0.99** | 1.02 | 1.08 | 1.10 | 1.14 | 1.22 |
| Hikurangi | 1.27 | 1.50 | 1.66 | **1.80** | 1.92 | 1.98 | 2.03 | 2.05 | 2.44 | 2.46 |
| Kapiti/Manawatu | 2.88 | 3.32 | 3.46 | 4.03 | 4.06 | **5.44** | 5.44 | 4.67 | 5.74 | 5.74 |
| Boso | 0.63 | 0.93 | 1.22 | 1.42 | 1.95 | 2.49 | 3.79 | 4.17 | 4.09 | 4.42 |
| Bungo | 5.75 | **6.44** | 6.66 | 7.06 | 7.22 | 7.31 | 7.10 | 7.06 | 6.65 | 6.86 |
| Yaeyama | **0.57** | 0.59 | 0.62 | 0.65 | 0.72 | 1.10 | 1.16 | 2.00 | 2.72 | 3.24 |
| Cook Inlet | 1.14 | 1.93 | 3.03 | 5.23 | 6.18 | 7.07 | – | – | – | – |
| Nicoya | 0.47 | 0.62 | 0.77 | 0.94 | 1.05 | 1.22 | 1.44 | **1.52** | 1.57 | 1.57 |
| Guerrero | 2.85 | 2.85 | 3.46 | 3.46 | **4.04** | 4.22 | 4.22 | 4.22 | 4.04 | 4.04 |
| Oaxaca | 1.51 | 2.39 | 2.81 | – | – | – | – | – | – | – |
| Manta | 0.45 | 0.57 | **0.53** | 0.58 | 0.65 | 0.96 | 1.09 | 1.17 | 1.09 | 1.41 |

**Table S6. Hikurangi transitions and earthquakes.** For each class of earthquakes, the number of the 72 GNSS-picked transitions at the seven Hikurangi stations with at least one earthquake within $\pm W$ days, against the number expected when the transitions of all stations are shifted together by one random circular lag (5000 lags), with $p$ (the share of lags giving as many or more) in parentheses. USGS earthquakes are counted within 300 km and GeoNet earthquakes within 150 or 100 km of the stations (Text S7). M4+ earthquakes occur within a few weeks of almost any date and do not separate transitions from random times.

| Earthquakes | $W = 30$ d | $W = 60$ d | $W = 90$ d |
|---|---|---|---|
| USGS M5+, <60 km deep, 300 km | 35 / 26.9 (0.054) | 59 / 42.1 (0.001) | 63 / 53.0 (0.004) |
| USGS M5.5+, <60 km deep, 300 km | 15 / 8.3 (0.031) | 24 / 15.5 (0.026) | 29 / 22.3 (0.062) |
| GeoNet M4.5+, <40 km deep, 150 km | 30 / 24.5 (0.106) | 45 / 39.8 (0.130) | 54 / 50.5 (0.235) |
| GeoNet M4+, <40 km deep, 100 km | 39 / 38.2 (0.481) | 56 / 55.3 (0.481) | 61 / 63.5 (0.840) |

**Table S7. Shared-parameter control by margin.** One set of seven physics parameters per station, shared by every cycle, with one level per cycle (Text S6). Median $R^2$ over the series of each margin with GNSS-picked transitions and with random transitions (median of five random sets per series), and the share of all comparisons in which the picked transitions fit better. Random sets have the same number of transitions as the picked set, so a better fit at the picked transitions shows that a single cycle shape locks onto the observed transitions. Per-station values are in Table S12.

| Margin | Series | $R^2$ picked | $R^2$ random | Picked better |
|---|---|---|---|---|
| Cascadia | 8 | 0.48 | 0.38 | 100% |
| Hikurangi | 7 | 0.73 | 0.42 | 100% |
| Kapiti/Manawatu | 3 | 0.70 | 0.39 | 100% |
| Boso | 16 | 0.67 | 0.58 | 80% |
| Bungo Channel | 8 | 0.67 | 0.51 | 70% |
| Yaeyama | 3 | 0.79 | 0.71 | 87% |
| Cook Inlet | 4 | 0.84 | 0.76 | 65% |
| Nicoya | 10 | 0.43 | 0.30 | 72% |
| Guerrero | 3 | 0.55 | 0.56 | 47% |
| Oaxaca | 3 | 0.85 | 0.78 | 80% |
| Manta | 4 | 0.47 | 0.40 | 70% |
| All | 69 | 0.63 | 0.49 | 80% |

**Table S8. Brittle earthquakes during releases.** Rate ratio of declustered earthquakes inside to outside the release windows, which run from each transition onset to the lowest point of the release, with the one-sided $p$-value against shifting all release windows of a margin together by one random circular lag (1000 lags). A ratio of 1 means no change. Near-station earthquakes are shallower than 30 km and within 50 km of a station, and the slow slip patches are defined in Text S7. Each margin is tested at two magnitude thresholds, $M_c$ and $M_c + 0.5$, separated by a slash, and margins are labeled by the depth of their slow slip.

| Margin (SSE depth) | Target | $M_{\min}$ | Earthquakes | Rate ratio ($p$) |
|---|---|---|---|---|
| Hikurangi (shallow) | near-station, GeoNet | 3.3 / 3.8 | 377 / 124 | 1.33 (0.004) / 1.02 |
| Hikurangi (shallow) | 0–15 km, 100 km | 3.3 | 100 | 1.60 (0.010) |
| Hikurangi (shallow) | SSE patch, GeoNet | 3.0 / 3.5 | 499 / 203 | 1.24 (0.013) / 1.17 (0.21) |
| Boso (shallow) | SSE patch, JMA | 1.5 / 2.0 | 784 / 300 | 1.20 (0.032) / 1.29 (0.034) |
| Manta (shallow) | near-station, ISC | 4.2 / 4.7 | 24 / 6 | 1.66 (0.07) / 2.45 (0.04) |
| Kapiti/Manawatu (deep) | near-station, GeoNet | 3.3 / 3.8 | 267 / 106 | 0.88 (0.87) / 0.76 (0.95) |
| Bungo (deep) | near-station, JMA | 0.8 / 1.3 | 6065 / 2296 | 1.23 (0.04) / 1.13 (0.21) |
| Bungo (deep) | low-frequency events | – | – | 1.7–1.9 ($\leq$0.03) |
| Yaeyama (deep) | near-station, JMA | 1.2 / 1.7 | 3671 / 1746 | 0.98 / 0.97 |
| Cook Inlet (deep) | near-station | 2.2 / 2.7 | 1025 / 321 | 0.86 / 0.86 |
| Cascadia (deep) | brittle / tremor | 1.4 / – | 3859 / – | 0.88 / 1.7–3.8 |

**Table S9. Earthquake rate during releases by hypocentral depth.** Rate ratio of declustered earthquakes within 100 km of the nearest station at $M \geq M_c$ inside to outside the release windows, with the one-sided $p$-value and the number of earthquakes in parentheses. The null shifts the release windows of every station of a margin together by one random circular lag (1000 lags). $f$ is the threshold fraction used for the transitions (the plateau, or 0.20 where there is none). In Hikurangi the increase is concentrated at 0–15 km, and in the Bungo Channel low-frequency events (LFE) rise at 15–50 km, at the depth of the slow slip.

| Margin | Catalog | $M_c$ | $f$ | 0–15 km | 15–30 km | 30–50 km | 50–100 km |
|---|---|---|---|---|---|---|---|
| Hikurangi | GeoNet | 3.3 | 0.30 | 1.60 (0.010, 100) | 1.27 (0.053, 319) | 1.15 (0.142, 412) | 1.34 (0.055, 196) |
| Boso | JMA | 1.3 | 0.20 | 0.98 (0.570, 1024) | 0.95 (0.773, 1418) | 0.99 (0.545, 2031) | 0.97 (0.640, 4447) |
| Manta | ISC | 4.2 | 0.25 | 1.15 (0.369, 36) | 1.69 (0.091, 23) | 0.51 (0.853, 7) | 1.40 (0.574, 2) |
| Nicoya | ComCat | 4.5 | 0.50 | 1.28 (0.416, 14) | 1.71 (0.124, 16) | 1.48 (0.304, 13) | 1.34 (0.337, 11) |
| Kapiti/Manawatu | GeoNet | 3.3 | 0.40 | 1.09 (0.290, 124) | 1.05 (0.330, 314) | 1.07 (0.364, 283) | 1.19 (0.116, 236) |
| Cascadia | ComCat | 1.4 | 0.35 | 0.88 (0.974, 1758) | 0.88 (0.935, 2414) | 0.86 (0.961, 509) | 0.88 (0.808, 222) |
| Bungo Channel | JMA | 0.8 | 0.20 | 1.31 (0.025, 5072) | 1.18 (0.241, 4854) | 1.24 (0.156, 6541) | 1.32 (0.204, 2242) |
| Bungo Channel (LFE) | JMA LFE | 0.2 | 0.20 | – | 1.86 (0.029, 985) | 1.65 (0.001, 2996) | – |
| Yaeyama | JMA | 1.8 | 0.15 | 0.96 (0.731, 883) | 1.03 (0.252, 1209) | 1.01 (0.462, 785) | 0.99 (0.594, 1034) |
| Cook Inlet | ComCat | 2.2 | 0.20 | 0.95 (0.714, 850) | 0.95 (0.668, 829) | 1.03 (0.435, 1061) | 1.02 (0.440, 919) |
| Guerrero | USGS | 4.2 | 0.35 | 1.23 (0.173, 66) | 0.83 (0.830, 31) | 0.81 (0.853, 16) | 1.27 (0.472, 5) |
| Oaxaca | USGS | 4.2 | 0.20 | 0.96 (0.621, 25) | 0.86 (0.762, 36) | 0.67 (0.878, 24) | 0.38 (0.971, 32) |

**Table S10. Boso slow slip patch before and after the 2011 Tohoku earthquake.** Rate ratio of JMA earthquakes on the slow slip patch (34.8–35.6°N, 140.2–141.0°E, 10–35 km) inside to outside the release windows, with the one-sided $p$-value in parentheses, by minimum magnitude, period, and threshold fraction $f$. The increase comes from the years before 2011 at $M \geq 1.5$ and from the years after 2011 at $M \geq 2.5$, when the Boso recurrence shortened.

| $M_{\min}$ | Period | Earthquakes | $f = 0.2$ | $f = 0.3$ | $f = 0.4$ | $f = 0.5$ |
|---|---|---|---|---|---|---|
| 1.5 | all | 784 | 1.20 (0.032) | 1.19 (0.198) | 1.20 (0.169) | 1.20 (0.212) |
| 1.5 | pre-2011 | 223 | 1.32 (0.031) | 1.22 (0.308) | 1.24 (0.252) | 1.30 (0.174) |
| 1.5 | post-2011 | 561 | 1.02 (0.459) | 1.17 (0.301) | 1.15 (0.339) | 1.01 (0.503) |
| 2.5 | all | 133 | 1.32 (0.060) | 1.60 (0.076) | 1.50 (0.104) | 1.44 (0.131) |
| 2.5 | pre-2011 | 41 | 1.14 (0.373) | 1.40 (0.239) | 1.25 (0.273) | 1.30 (0.261) |
| 2.5 | post-2011 | 92 | 1.61 (0.083) | 1.80 (0.050) | 1.86 (0.032) | 1.72 (0.111) |

**Table S11. Forecast skill by margin.** RMSE-based skill, which favors forecasts that barely move (Text S8). Forecasts are issued every 10 days from 100 days before each of the two most recent transitions at every station and extend one year (Text S8). Physics, Savitzky-Golay, and raw apply the same phase-space forecast to the physics filter, the Savitzky-Golay filter, and the raw residuals, and trend extrapolates the last 90 days. The percentile is the rank of the RMSE between each forecast and the displacement that followed its start among the RMSEs against the displacement that followed 300 random dates at the same station. A value of 50 means no information and lower is better, and values are means over the transitions of each margin. Release size is the largest 60-day drop in the forecast divided by the observed release (median over transitions).

| | | Percentile among random futures | | | | Release size | | |
|---|---|---|---|---|---|---|---|---|
| Margin | Transitions | Physics | Sav.-Golay | Raw | Trend | Physics | Sav.-Golay | Raw |
| Cascadia | 16 | 35 | 34 | 30 | 52 | 0.50 | 0.42 | 0.07 |
| Hikurangi | 14 | 42 | 38 | 64 | 78 | 0.86 | 0.68 | 0.02 |
| Kapiti/Manawatu | 6 | 75 | 59 | 69 | 81 | 0.24 | 0.19 | 0.03 |
| Boso | 32 | 53 | 58 | 53 | 64 | 0.64 | 0.35 | 0.02 |
| Bungo Channel | 16 | 86 | 82 | 87 | 69 | 0.07 | 0.06 | 0.00 |
| Yaeyama | 6 | 44 | 39 | 44 | 65 | 1.09 | 0.77 | 0.08 |
| Cook Inlet | 7 | 50 | 64 | 65 | 66 | 0.52 | 0.29 | 0.01 |
| Nicoya | 18 | 56 | 52 | 67 | 69 | 0.72 | 0.51 | 0.04 |
| Guerrero | 6 | 49 | 55 | 60 | 85 | 0.44 | 0.27 | 0.02 |
| Oaxaca | 6 | 61 | 70 | 60 | 75 | 0.22 | 0.14 | 0.02 |
| Manta | 8 | 45 | 51 | 47 | 51 | 1.43 | 0.73 | 0.13 |

Table S12: **Fit quality at every station.** Two-mode $R^2$ with GNSS-picked transitions (median over fifteen Differential Evolution runs) and the number of transitions, followed by the shared-parameter control (Text S6, Table S7), the $R^2$ with one set of physics parameters per station at the picked transitions and at random ones (median of five sets). Records split at a great earthquake are listed as pre and post series. For Cascadia the two-mode $R^2$ is followed in parentheses by the single-mode $R^2$ used in the main text, with one step at the 2015.7 antenna change. Guerrero station ZIHU is left out (Fig. S10).

| | | Two-mode fit | | Shared parameters | |
| --- | --- | --- | --- | --- | --- |
| Margin | Series | $R^2$ | Transitions | $R^2$ picked | $R^2$ random |
| Cascadia | ALBH | 0.36 (0.12) | 38 | 0.41 | 0.26 |
| | NANO | 0.68 (0.39) | 16 | 0.76 | 0.67 |
| | NEAH | −0.01 (0.11) | 37 | 0.38 | 0.33 |
| | PGC5 | 0.52 (0.22) | 22 | 0.58 | 0.46 |
| | SC02 | 0.62 (0.30) | 23 | 0.52 | 0.38 |
| | SEAT | 0.27 (0.11) | 33 | 0.37 | 0.19 |
| | SEDR | 0.24 (0.17) | 33 | 0.43 | 0.37 |
| | UCLU | 0.43 (0.21) | 37 | 0.52 | 0.49 |
| Hikurangi | CKID | 0.83 | 11 | 0.79 | 0.43 |
| | CNST | 0.90 | 13 | 0.71 | 0.49 |
| | GISB | 0.90 | 13 | 0.82 | 0.41 |
| | KOKO | 0.80 | 13 | 0.54 | 0.39 |
| | MAHI | 0.84 | 11 | 0.63 | 0.32 |
| | PAWA | 0.75 | 6 | 0.73 | 0.49 |
| | PORA | 0.81 | 5 | 0.73 | 0.42 |
| Kapiti/Manawatu | DNVK | 0.81 | 5 | 0.53 | 0.22 |
| | KAPT | 0.84 | 4 | 0.70 | 0.39 |
| | TAKP | 0.84 | 4 | 0.82 | 0.39 |
| Boso | I037 (post) | 0.62 | 10 | 0.80 | 0.59 |
| | I037 (pre) | 0.59 | 13 | 0.63 | 0.56 |
| | I039 (post) | 0.45 | 22 | 0.57 | 0.57 |
| | I039 (pre) | 0.55 | 11 | 0.66 | 0.62 |
| | I041 (post) | 0.84 | 7 | 0.84 | 0.53 |
| | I041 (pre) | 0.71 | 8 | 0.65 | 0.59 |
| | I044 (post) | 0.70 | 13 | 0.62 | 0.61 |
| | I044 (pre) | 0.71 | 9 | 0.69 | 0.60 |
| | I045 (post) | 0.59 | 7 | 0.34 | 0.33 |
| | I045 (pre) | 0.67 | 20 | 0.73 | 0.69 |
| | I047 (post) | 0.32 | 22 | 0.56 | 0.44 |
| | I047 (pre) | 0.80 | 6 | 0.77 | 0.65 |
| | J226 (post) | 0.85 | 4 | 0.74 | 0.40 |
| | J226 (pre) | 0.77 | 10 | 0.74 | 0.55 |
| | J227 (post) | 0.68 | 13 | 0.73 | 0.60 |
| | J227 (pre) | 0.76 | 3 | 0.64 | 0.31 |
| Bungo Channel | J085 | 0.92 | 4 | 0.44 | 0.45 |
| | J086 | 0.91 | 5 | 0.67 | 0.68 |
| | J436 | 0.96 | 2 | 0.74 | 0.62 |
| | J437 | 0.81 | 4 | 0.76 | 0.39 |
| | J447 | 0.80 | 8 | 0.56 | 0.54 |
| | J448 | 0.95 | 4 | 0.52 | 0.51 |
| | J449 | 0.84 | 3 | 0.75 | 0.37 |
| | J681 | 0.78 | 3 | 0.67 | 0.52 |

Table S12: **Fit quality at every station.** Two-mode $R^2$ with GNSS-picked transitions (median over fifteen Differential Evolution runs) and the number of transitions, followed by the shared-parameter control (Text S6, Table S7), the $R^2$ with one set of physics parameters per station at the picked transitions and at random ones (median of five sets). Records split at a great earthquake are listed as pre and post series. For Cascadia the two-mode $R^2$ is followed in parentheses by the single-mode $R^2$ used in the main text, with one step at the 2015.7 antenna change. Guerrero station ZIHU is left out (Fig. S10).

| | | Two-mode fit | | Shared parameters | |
|---|---|---|---|---|---|
| Margin | Series | $R^2$ | Transitions | $R^2$ picked | $R^2$ random |
| Yaeyama | J500 | 0.81 | 45 | 0.81 | 0.81 |
| | J750 | 0.65 | 52 | 0.79 | 0.71 |
| | J751S | 0.72 | 52 | 0.76 | 0.71 |
| Cook Inlet | AC11 | 0.92 | 7 | 0.75 | 0.85 |
| | AC20 | 0.82 | 10 | 0.82 | 0.79 |
| | ATW2 | 0.83 | 3 | 0.86 | 0.68 |
| | ZAN1 | 0.92 | 4 | 0.89 | 0.73 |
| Nicoya | BON2 (post) | 0.75 | 4 | 0.58 | 0.32 |
| | BON2 (pre) | 0.64 | 2 | 0.59 | 0.44 |
| | GRZA (post) | −0.50 | 12 | 0.30 | 0.14 |
| | GRZA (pre) | 0.07 | 5 | 0.37 | 0.31 |
| | HUA2 (post) | 0.39 | 6 | 0.60 | 0.29 |
| | HUA2 (pre) | 0.55 | 3 | 0.49 | 0.32 |
| | IND1 (post) | −0.19 | 11 | 0.18 | 0.14 |
| | IND1 (pre) | 0.03 | 6 | 0.11 | 0.20 |
| | QSEC (post) | 0.47 | 6 | 0.24 | 0.28 |
| | QSEC (pre) | 0.54 | 4 | 0.55 | 0.48 |
| Guerrero | ACYA | 0.86 | 3 | 0.45 | 0.48 |
| | TNAT | 0.88 | 3 | 0.59 | 0.59 |
| | TNMQ | 0.91 | 3 | 0.55 | 0.56 |
| Oaxaca | OAX2 | 0.93 | 3 | 0.85 | 0.74 |
| | OXPE | 0.92 | 7 | 0.77 | 0.78 |
| | TNNX | 0.98 | 7 | 0.91 | 0.88 |
| Manta (Ecuador) | CSEC (post) | 0.43 | 4 | 0.58 | 0.54 |
| | CSEC (pre) | 0.35 | 9 | 0.52 | 0.49 |
| | ESMR (post) | −0.14 | 8 | 0.34 | 0.31 |
| | ESMR (pre) | 0.10 | 16 | 0.42 | 0.31 |

**Table S13. Forecast quality norms.** Physics-filter and Savitzky-Golay forecasts compared on four norms of the cycle and on RMSE, over 61 series with Cascadia left out (Text S8). Per series, amplitude, recurrence, and RMSE are the median over its forecasts, and the release norms are the share of its forecasts. The table gives the median over series, the share of series in which the physics filter is better, and the paired Wilcoxon $p$. Amplitude is the range of the one-year forecast over the observed range (1 = equal). Recurrence is the typical factor between the forecast cycle length and the past recurrence (1 = equal), for the 32 series with a recurrence below 700 days. Release detected is the share of forecasts with a 60-day drop of at least half the observed release, and release timing the same with the drop within 90 days of the transition. RMSE is the one-year RMSE over the observed range.

| Norm | Physics | Sav.-Golay | Physics better | $p$ |
|---|---|---|---|---|
| Amplitude | 0.82 | 0.43 | 69% | $< 0.001$ |
| Recurrence | $\times 1.71$ | $\times 2.26$ | 69% | 0.005 |
| Release detected | 0.50 | 0.36 | 70% | $< 0.001$ |
| Release timing | 0.27 | 0.18 | 51% (31% worse) | 0.021 |
| RMSE | 0.59 | 0.50 | 35% | 0.001 |

## References From the Supporting Information



\end{document}